\documentclass[aps,pre,reprint,groupedaddress,amsmath,amssymb]{revtex4-2}
\usepackage{amsmath,amssymb,amsthm,bm}
\usepackage{graphicx,booktabs,array}
\graphicspath{{./}}
\usepackage[hidelinks]{hyperref}
\newcommand{\ii}{i}
\newcommand{\ee}{\mathrm{e}}
\newcommand{\OO}{\mathcal O}
\newcommand{\R}{\mathbb R}
\newcommand{\one}{\boldsymbol 1}
\newcommand{\diag}{\operatorname{diag}}

\newtheorem{proposition}{Proposition}
\newtheorem{theorem}[proposition]{Theorem}
\newtheorem{lemma}[proposition]{Lemma}
\allowdisplaybreaks
\newcommand{\KNpanel}[4]{%
	\begin{minipage}[t]{#1\textwidth}
		\centering
		\includegraphics[width=\linewidth]{#2}\par
		\vspace{1pt}{\footnotesize (#3) #4\par}
	\end{minipage}%
}
\begin{document}
\title{Transient focusing and spectral broadening in synchronized soliton collisions}
 \author{Xin-Yu Liu}
 \author{Rui Guo}
 \email{Contact author: gr81@sina.com}
 \affiliation{School of Mathematics, Taiyuan University of Technology, Taiyuan 030024, China}
 \begin{abstract}
 	Spectral broadening during transient focusing depends on both the amplitude and spatial phase distributions of the wave field. We investigate their relative contributions in synchronized soliton collisions using multi-soliton solutions of the derivative nonlinear Schr\"odinger (DNLS) equation with zero boundary conditions. By establishing conditions for single-point synchronization and a compatibility criterion for multi-point synchronization, we construct distinct collision configurations at fixed discrete eigenvalues. Numerical comparisons based on spectral-variance decomposition show that spatial phase variations can contribute more to spectral broadening than amplitude variations. Across different collision events, broader spectra can even accompany weaker spatial concentration of wave intensity. At synchronization, the collision cores studied here closely resemble exact DNLS rational rogue-wave solutions in both the local complex field and Fourier magnitude after amplitude fitting and phase alignment.
 	
 \end{abstract}
 \maketitle
\section{Introduction}
Transient focusing of wave energy is a fundamental phenomenon in dispersive wave systems~\cite{LonguetHiggins1974,Kharif2003,Dudley2019}. Energy initially distributed over a broad region can briefly concentrate in a much smaller region, sharply increasing the local energy density before gradually dispersing again~\cite{Rapp1990,Kharif2008}. Since deep-water gravity waves are dispersive, suitably chosen initial phases allow different frequency components to interfere constructively at a prescribed position and time~\cite{Pizzo2016}. Such linear dispersive focusing leaves the Fourier amplitudes and the power spectrum unchanged. Nonlinear interactions, by contrast, can redistribute energy among frequencies. In wave-tank experiments, Baldock et al.~\cite{Baldock1996} observed that nonlinear interactions produced a higher, narrower central crest near the focus, accompanied by energy transfer among harmonics. Through experiments and numerical simulations, Tian et al.~\cite{Tian2011} quantified energy transfers between frequency bands by comparing Fourier spectra. The joint evolution of the waveform and its Fourier spectrum thus characterizes both the spatial concentration of wave energy and its distribution across scales.

Transient focusing in nonlinear wave systems is often accompanied by substantial spectral broadening. Such broadening has been observed during the formation of Peregrine waves in water, the self-compression of infrared pulses, and the localization of magnetic perturbations induced by the modulational instability of Alfv\'en waves~\cite{Chabchoub2012,Brahms2020,Nariyuki2006}. However, spatial concentration and spectral width do not always follow the same trend. In three-dimensional surface gravity wave groups, the Fourier spectrum broadens during focusing and continues to broaden during defocusing~\cite{Barratt2021}. For a complex wave field, the amplitude profile determines the spatial concentration of intensity, whereas the Fourier spectrum also depends on the spatial phase. In optical fibers, self-phase modulation can partially compensate for an initial negative chirp and narrow the spectrum~\cite{Washburn2000}. Understanding the relationship between spatial concentration and spectral broadening during transient focusing therefore requires distinguishing the contributions of amplitude variations and phase modulation.

For spatially localized solutions of the focusing nonlinear Schr\"odinger (NLS) equation, conservation of mass, momentum, and the Hamiltonian~\cite{Zakharov1972} provides an exact relation between the spatial concentration of wave intensity and the variance of the Fourier spectrum. When the nonlinear term involves spatial derivatives, the structure of the conservation laws changes. We therefore consider the derivative nonlinear Schr\"odinger (DNLS) equation in the Kaup--Newell form~\cite{Kaup1978}
\begin{equation}
	\label{eq:kn}
	\mathrm{i}q_t+q_{xx}+\mathrm{i}\left(|q|^2q\right)_x=0,
\end{equation}
where $x$ and $t$ denote space and time, respectively, and $q(x,t)$ is a complex field. The DNLS equation describes weakly nonlinear Alfv\'en waves propagating parallel to a uniform background magnetic field in a cold plasma~\cite{Mio1976,IchikawaAbe1988}. The real and imaginary parts of $q$ represent the two components of the normalized transverse magnetic perturbation. Its magnetic energy density is proportional to $|q|^2$, and its orientation is given by the phase of $q$~\cite{Nariyuki2006}. Unlike fundamental bright solitons of the focusing NLS equation, bright solitons of the DNLS equation exhibit an intrinsic chirp. Even after removal of the linear carrier phase, their spatial phase gradient retains a component proportional to the local intensity~\cite{Kaup1978}. This intrinsic coupling between amplitude and spatial phase makes the DNLS equation a natural model for examining their respective contributions to spectral broadening during transient focusing.

For a single bright soliton of the DNLS equation, the amplitude and spatial phase-gradient profiles translate without changing shape, so the spatial concentration and spectral width remain constant. Multi-soliton interactions can produce substantial changes in the amplitude and spatial phase over a short time while preserving the asymptotic amplitudes and velocities of individual solitons~\cite{Zabusky1965,Hirota1971,Zakharov1972}. The phase dependence of soliton interactions has been studied in optical fibers~\cite{Gordon1983,Mitschke1987,Smith1989}, while matter-wave experiments have directly demonstrated the effect of relative phase on the density profile in the collision region~\cite{Nguyen2014}. Experiments in a recirculating optical fiber loop have further shown how relative phase affects the waveform during two-soliton collisions and how initial positions determine the collision configuration of three solitons~\cite{Copie2023}. Thus, the dependence of soliton interactions on relative positions and phases allows control of transient focusing during collisions.

Early work on exact multi-soliton solutions demonstrated that phase control can lead to substantial pulse compression~\cite{Akhmediev1991}. For the focusing NLS equation, Sun~\cite{Sun2016} established conditions for single-point synchronization by aligning the centers and phases of the asymptotic middle states at a prescribed space-time point. The amplitude at this point equals the sum of the individual soliton amplitudes. Girotti et al.~\cite{Girotti2025} further investigated the universality of the local collision profile in a particular large-$N$ limit. In a multi-soliton field, however, localized high-amplitude events can also arise from coherent collisions involving only a subset of the solitons~\cite{Gelash2018,Didenkulova2019}. The remaining solitons can induce position and phase shifts that affect the synchronization conditions for this subset~\cite{Agafontsev2021}. When different subsets synchronize at distinct space-time points, the position and phase conditions for each shared soliton must be compatible across these events. Deng et al.~\cite{Deng2026} established compatibility conditions for multi-point synchronization and analyzed the tunability of collision configurations.

Previous studies derived explicit multi-soliton solutions of the DNLS equation~\cite{Zhou2007,Zhang2023} and an amplitude-sum relation for specific collision configurations~\cite{Zhou2022}. In the inverse scattering representation of reflectionless multi-soliton solutions, the discrete eigenvalues determine the asymptotic amplitudes and velocities of individual solitons, while the norming constants encode their positions and phases. Here, we investigate the conditions for single-point and multi-point synchronization in the DNLS equation, accounting for the effects of spectator solitons on the reconstructed field. By varying the norming constants at fixed discrete eigenvalues, we construct different synchronized collision configurations to compare their spatial concentration and Fourier spectra.

The local structure of synchronized collision cores can be compared with that of rational rogue waves. The Peregrine solution of the focusing NLS equation is localized in space and time on a nonzero background~\cite{Peregrine1983}. Numerical studies of multi-soliton collisions on a zero background have shown that low-order rational rogue waves can closely approximate both the amplitude profile near the peak and its temporal evolution~\cite{Gelash2018,Agafontsev2021}. Wave-tank experiments with degenerate two-soliton solutions have also revealed a local resemblance between zero-background focusing waveforms and the Peregrine solution~\cite{Chabchoub2021}. In optical fibers, measurements near maximum pulse compression have shown agreement with the Peregrine solution in both amplitude and phase~\cite{Tikan2017}. The Peregrine solution also exhibits a characteristic triangular Fourier spectrum on a semilogarithmic scale during focusing, as predicted analytically~\cite{Akhmediev2011} and confirmed in wave-tank experiments~\cite{Chabchoub2012}. For the DNLS equation, the intrinsic chirp of bright solitons makes it particularly important to examine whether similarities in amplitude extend to the spatial phase and local Fourier spectrum. We use first- and second-order rational rogue-wave solutions of the DNLS equation~\cite{Zhang2014} as local analytical templates to assess this similarity and its extent in space and time.

Section~II introduces the reflectionless multi-soliton solutions of the DNLS equation under zero boundary conditions, asymptotic middle states, and synchronization conditions. Section~III derives the complex field value at complete synchronization, the multi-point compatibility criterion, and finite-separation error estimates. Section~IV examines spatial concentration and spectral broadening at fixed discrete eigenvalues. Section~V assesses local approximations of the collision cores by rational rogue-wave solutions. Section~VI discusses the results and presents our conclusions. The appendices provide detailed derivations and numerical checks.

\section{Soliton solutions and synchronization conditions}
\subsection{Soliton solutions and asymptotic states}

We consider Eq.~\eqref{eq:kn} under zero boundary conditions,
\[
q(x,t)\to 0 \quad \text{as } |x|\to\infty.
\]
Let $\lambda_j=\mu_j+\ii\nu_j$, with $\mu_j,\nu_j>0$
and $j=1,\ldots,N$, be simple discrete eigenvalues in the
first quadrant. The remaining discrete eigenvalues are
determined by the spectral symmetries. In the reflectionless
case, the $N$-soliton solution admits the following
determinant representation~\cite{Zhang2023}
	\begin{equation}
		q_{N}=4\ii
		\left[\frac{\det(A+\bm\eta Y_0\Omega)}{\det A}\right]^{-2}
		\left[\frac{\det(A+\bm\eta\one^{\mathsf T})}{\det A}-1\right],
		\label{eq:det}
	\end{equation}
	where $A=I-\widetilde\Omega\Omega$, $\bm\eta=(\eta_1,\ldots,\eta_N)^{\mathsf T}$,
	$Y_0=(-2/\bar\lambda_1,\ldots,-2/\bar\lambda_N)$, and
\begin{equation*}
\begin{gathered}
		\eta_j=r_j\ee^{-2\ii\theta_j},\quad \theta_j=\lambda_j^2x+2\lambda_j^4t,\\ \Omega_{jm}=-\frac{2\bar\eta_j\bar\lambda_j}
		{\bar\lambda_j^{\,2}-\lambda_m^2},
		\quad \widetilde\Omega_{jm}=\frac{2\eta_j\bar\lambda_m}
		{\lambda_j^2-\bar\lambda_m^{\,2}}.
	\end{gathered}
\end{equation*}
	Here, $I$ is the $N\times N$ identity, $\one$ is the column of ones, and the overbar and $\mathsf T$ denote complex conjugation and transpose. An equivalent linear system for reconstructing $q_N$ is derived in Appendix~\ref{app:linear_reconstruction}. The constants $r_j$ are given by
	$r_j=b_j/a'(\lambda_j)$, where $b_j\ne0$ relates the Jost solutions at
	$\lambda=\lambda_j$. With the normalization $a(0) = 1$, the scattering coefficient $a(\lambda)$ in the reflectionless case is given by \cite{Zhou2007}
	\begin{equation}
		a(\lambda)=\prod_{k=1}^N
		\frac{\lambda^2-\lambda_k^2}{\lambda^2-\bar\lambda_k^{\,2}}
		\frac{\bar\lambda_k^{\,2}}{\lambda_k^2}.
	\end{equation}
	Differentiating $a(\lambda)$ and evaluating at $\lambda=\lambda_j$,
	we obtain
	\begin{equation}
		r_j=b_j\frac{\lambda_j(\lambda_j^2-\bar\lambda_j^{\,2})}
		{2\bar\lambda_j^{\,2}}
		\prod_{\substack{k=1\\k\ne j}}^N
		\frac{(\lambda_j^2-\bar\lambda_k^{\,2})\lambda_k^2}
		{(\lambda_j^2-\lambda_k^2)\bar\lambda_k^{\,2}},
		\quad b_j=\ee^{s_j+\ii\alpha_j},
		\label{eq:explicitresidue}
	\end{equation}
	where $s_j,\alpha_j\in\mathbb R$ are the position and phase parameters, respectively. Let $\mathcal S=\{1,\ldots,N\}$ and let $\mathcal U$ be any nonempty subset of $\mathcal S$. To simplify the notation, define
	\begin{align}
		F_{jk}
		&=\frac{(\lambda_j^2-\bar\lambda_k^{\,2})\lambda_k^2}
		{(\lambda_j^2-\lambda_k^2)\bar\lambda_k^{\,2}}
		=\ee^{\rho_{jk}+\ii\varphi_{jk}},
		\quad j\ne k,
		\label{eq:F}\\
		B_j^{(\mathcal U)}
		&=\frac{\lambda_j(\lambda_j^2-\bar\lambda_j^{\,2})}
		{2\bar\lambda_j^{\,2}}
		\prod_{k\in\mathcal U\setminus\{j\}}F_{jk},
		\quad j\in\mathcal U\subseteq\mathcal S.
		\label{eq:B}
	\end{align}
	Here $\rho_{jk}=\log|F_{jk}|$ and $\varphi_{jk}=\arg F_{jk}$ modulo $2\pi$.
	Setting $N=1$ in Eq.~\eqref{eq:det}, with $r_1=B_1^{(\{1\})}\ee^{s_1+\ii\alpha_1}$, gives the one-soliton solution
	\begin{equation}
		q_1(x,t;s_1,\alpha_1)=
		\frac{4\mu_1\nu_1}{|\lambda_1|}
		\frac{\cosh(\xi_1-\ii\beta_1)}
		{\cosh^2(\xi_1+\ii\beta_1)}
		\ee^{\ii[\alpha_1-\Psi_1(x,t)+\pi]},
		\label{eq:single}
	\end{equation}
	where
	\begin{equation}
		\begin{aligned}
			&\xi_1=s_1+\kappa_1(x-v_1t),
			\quad \beta_1=\arg\lambda_1,\\
			&\kappa_1=4\mu_1\nu_1,\quad v_1=4(\nu_1^2-\mu_1^2),\\
			&\Psi_1(x,t)
			=2(\mu_1^2-\nu_1^2)x
			+4(\mu_1^4+\nu_1^4-6\mu_1^2\nu_1^2)t .
		\end{aligned}
		\label{eq:kinematics}
	\end{equation}
	Its modulus is
\begin{equation}
	\begin{aligned}
		|q_1|
		&=\frac{4\mu_1\nu_1}
		{\sqrt{\mu_1^2\cosh^2\xi_1+\nu_1^2\sinh^2\xi_1}}\\
		&=\frac{4\nu_1}
		{\sqrt{1+\dfrac{|\lambda_1|^2}{\mu_1^2}\sinh^2\xi_1}}
		\le 4\nu_1.
	\end{aligned}
	\label{eq:single_modulus}
\end{equation}
	The maximum $|q_1|=4\nu_1$ occurs at $\xi_1=0$, so the
	soliton center follows $x_1(t)=v_1t-\frac{s_1}{\kappa_1}.$
	Thus $v_1$ is the soliton velocity, and $s_1$ determines
	its initial position. The phase is
\begin{equation}
\begin{aligned}
		\arg q_1
		&=\alpha_1-3\arctan\!\left(\frac{\nu_1}{\mu_1}\tanh\xi_1\right) \\
		&-\Psi_1(x,t)+\pi\pmod{2\pi}.
		\label{eq:phase}
	\end{aligned}
\end{equation}
    At the soliton center, the phase reduces to $\alpha_1-\Psi_1(x_1(t),t)+\pi$ modulo $2\pi$. 
	
	Assume that the soliton velocities are distinct and ordered as
	$v_1>v_2>\cdots>v_N$. As $t\to\pm\infty$, the $j$th soliton has the asymptotic form
\begin{equation}
\begin{gathered}
		q_j^\pm(x,t)=
		\frac{4\mu_j\nu_j}{|\lambda_j|}
		\frac{\cosh(\xi_j^0\mp R_j-\ii\beta_j)}
		{\cosh^2(\xi_j^0\mp R_j+\ii\beta_j)}\\ {}\times\ee^{\ii[\alpha_j\mp P_j-\Psi_j(x,t)+\pi]},
		\label{eq:asymptotic}
	\end{gathered}
\end{equation}
	where
\begin{equation}
\begin{gathered}
		\xi_j^0=s_j+\kappa_j(x-v_jt),\\ R_j=\sum_{k=j+1}^N\rho_{jk}
		-\sum_{k=1}^{j-1}\rho_{jk},\\ P_j=\sum_{k=j+1}^N\varphi_{jk}
		-\sum_{k=1}^{j-1}\varphi_{jk}.
	\end{gathered}
\end{equation}
	The $j$th soliton retains its peak amplitude $4\nu_j$
	and velocity $v_j$ after the collision. By the one-soliton modulus formula,
	$|q_j^\pm|$ attains its maximum when $\xi_j^0\mp R_j=0$. Thus the corresponding center trajectories are
	\begin{equation}
		x_j^\pm(t)=v_jt-\frac{s_j\mp R_j}{\kappa_j}.
		\label{eq:asymcenters}
	\end{equation}
	The collision-induced position and phase-parameter shifts are $\Delta x_j=2R_j/\kappa_j$, $\Delta\alpha_j=-2P_j\pmod{2\pi}$. Following \cite{Sun2016}, we define the asymptotic middle state by
	\begin{equation}
		q_j^0(x,t)=\frac{4\mu_j\nu_j}{|\lambda_j|}
		\frac{\cosh(\xi_j^0-\ii\beta_j)}
		{\cosh^2(\xi_j^0+\ii\beta_j)}
		\ee^{\ii[\alpha_j-\Psi_j(x,t)+\pi]}.
		\label{eq:middlestate}
	\end{equation}
	At its center, where $\xi_j^0=0$, the asymptotic middle state has phase $\Phi_j^0(x,t):=\alpha_j-\Psi_j(x,t)+\pi$ modulo $2\pi$.
	\subsection{Single-point synchronization conditions}
	Fix a point $P=(x_*,t_*)$ and a phase parameter $\phi_*$. The asymptotic middle states of the $N$ solitons are synchronized at $P$ when
	\begin{equation}
		\xi_j^0(P)=0,\quad
		\Phi_j^0(P)=\phi_*+\pi\pmod{2\pi},
		\quad j\in\mathcal S.
		\label{eq:global_coordinate_alignment}
	\end{equation}
	Using the definitions of $\xi_j^0$ and $\Phi_j^0$, synchronization conditions become
	\begin{equation}
		s_j=-\kappa_j(x_*-v_jt_*),\quad
		\alpha_j=\Psi_j(x_*,t_*)+\phi_*\pmod{2\pi}.
		\label{eq:global_norming_choice}
	\end{equation}
	The exact value of the $N$-soliton field at the
	synchronized collision point $P$ is given in
	Theorem~\ref{thm:complete_value}.
	
	\subsection{Multi-point synchronization conditions}
	\label{sec:separatepoint_coordinates}
	Let $P_a=(x_a,t_a)$, $a=1,\ldots,M$, be distinct prescribed points, with $M\ge2$. At each $P_a$, let $\mathcal U_a\subseteq\mathcal S$, with $|\mathcal U_a|\ge2$, denote the index set of participating solitons. We prescribe $\phi_a+\pi$ modulo $2\pi$ as the common center phase of their effective asymptotic middle states. The sets $\mathcal U_a$ may have different sizes and may overlap. All events must be realized by the same $N$-soliton solution and hence by the same global norming constants $r_j$. For event $a$, the complementary set
	$J_a=\mathcal S\setminus\mathcal U_a$ contains the
	nonparticipating solitons. We partition $J_a$ according
	to the sign of $\xi_\ell^0(P_a)$:
	\begin{equation} 
		J_a^\pm=\{\ell\in J_a:\ \pm\xi_\ell^0(P_a)>0\}.
		\label{eq:event_separation}
	\end{equation}
	When the nonparticipating solitons are sufficiently
	separated from $P_a$, the local reduction in Appendix~\ref{app:reduction}
	gives the following effective data for the participating
	solitons:
	\begin{equation}
		\begin{aligned}
			r_j^{\mathrm{red},a}
			&=r_j\prod_{\ell\in J_a^+}F_{j\ell}^{-2}
			=B_j^{(\mathcal U_a)}
			\ee^{s_j^{\mathrm{red},a}+\ii\alpha_j^{\mathrm{red},a}},
			\\
			s_j^{\mathrm{red},a}
			&=s_j+\sum_{\ell\in J_a^-}\rho_{j\ell}
			-\sum_{\ell\in J_a^+}\rho_{j\ell},\\
			\alpha_j^{\mathrm{red},a}
			&=\alpha_j+\sum_{\ell\in J_a^-}\varphi_{j\ell}
			-\sum_{\ell\in J_a^+}\varphi_{j\ell},
			\quad j\in\mathcal U_a.
			\label{eq:local_coordinate_interface}
		\end{aligned}
	\end{equation}
	The asymptotic middle states determined by these effective
	data are synchronized at $P_a$ when
	\begin{equation}
		\begin{aligned}
			&s_j^{\mathrm{red},a}+\kappa_j(x_a-v_jt_a)=0,\\
			&\alpha_j^{\mathrm{red},a}-\Psi_j(P_a)
			=\phi_a\pmod{2\pi},
			\quad j\in\mathcal U_a.
		\end{aligned}
		\label{eq:local_coordinate_alignment}
	\end{equation}
	Combining Eqs.~\eqref{eq:local_coordinate_interface} and
	\eqref{eq:local_coordinate_alignment}, we obtain the equivalent synchronization conditions in terms of the global norming constants,
\begin{equation}
\begin{gathered}
		r_j=B_j^{(\mathcal U_a)}
		\ee^{2\ii\theta_j(P_a)+\ii\phi_a}
		\prod_{\ell\in J_a^+}F_{j\ell}^{\,2},
		\label{eq:multiple_norming_alignment}
	\end{gathered}
\end{equation}
where $j\in\mathcal U_a$, $a=1,\ldots,M.$ For prescribed spectator partitions, the local synchronization
conditions are compatible if and only if all events involving
the same soliton prescribe the same global norming constant.
Thus, for $j\in\mathcal U_a\cap\mathcal U_b$,
	\begin{equation}
		B_j^{(\mathcal U_a)}
		\ee^{2\ii\theta_j(P_a)+\ii\phi_a}
		\prod_{\ell\in J_a^+}F_{j\ell}^{\,2} =
		B_j^{(\mathcal U_b)}
		\ee^{2\ii\theta_j(P_b)+\ii\phi_b}
		\prod_{\ell\in J_b^+}F_{j\ell}^{\,2}.
		\label{eq:event_compatibility}
	\end{equation}
	The resulting norming constants must also satisfy the assumed partition conditions:
	\[
	\pm\xi_\ell^0(P_a)>0,
	\quad \ell\in J_a^\pm,
	\]
	where $\xi_\ell^0(P_a)
	=
	\log\left||r_\ell/B_\ell^{(\mathcal S)}\right|
	+\kappa_\ell(x_a-v_\ell t_a)$.
	To quantify the separation from the nonparticipating
	solitons, define
	\begin{equation}
		\Delta_a=
		\begin{cases}
			\displaystyle\min_{\ell\in J_a}
			|\xi_\ell^0(P_a)|, & J_a\ne\varnothing,\\[1ex]
			+\infty, & J_a=\varnothing.
		\end{cases}
	\end{equation}
	For sufficiently large $\Delta_a$, Theorem~\ref{thm:local_value} gives the field value at $P_a$ with an error estimate accounting for the finite separation.
	\section{Field values at synchronized collision points}
	We now evaluate the $N$-soliton solution at the
	synchronized collision points. For single-point
	synchronization, we derive an exact amplitude-sum
	identity. For multi-point synchronization, we obtain
	the corresponding local amplitudes with corrections
	due to the finite separation from the nonparticipating
	solitons.
	
	The determinant expression for the $N$-soliton solution
	in Eq.~\eqref{eq:det} can be written as
	\begin{equation}
		q_N=4\ii\omega^{-2}G,
		\label{eq:linear}
	\end{equation}
	where $\omega=1+Y_0f$ and $G=\one^{\mathsf T}g$.
	The vectors $f$ and $g$ satisfy
	$g=\bm\eta+EKf$ and $f=\bar E K^{\mathsf T}g$,
	with $E=\diag(\eta_1,\ldots,\eta_N)$ and
	$K_{jm}=2\bar\lambda_m/
	(\lambda_j^2-\bar\lambda_m^{\,2})$.
	This representation requires $\det A\ne0$ and
	$\omega\ne0$. Its derivation is given in
	Appendix~\ref{app:linear_reconstruction}.
	\subsection{Single-point synchronization: Exact field value}
	\label{sec:exact_sync}
	\begin{theorem}[Field value at single-point synchronization]
		\label{thm:complete_value}
		Suppose that the norming constants satisfy
		Eq.~\eqref{eq:global_norming_choice} at
		$P=(x_*,t_*)$ with phase parameter $\phi_*$.
		Then $A(P)$ is invertible, $\omega(P)\ne0$, and
		\begin{equation}
			q_N(P)=-4\ee^{\ii\phi_*}\sum_{j=1}^{N}\nu_j,
			\quad
			|q_N(P)|=\sum_{j=1}^{N}a_j,
			\quad a_j=4\nu_j.
			\label{eq:complete_value}
		\end{equation}
	\end{theorem}
	
	\begin{proof}
		Set $w=\ee^{\ii\phi_*}$.
		The synchronization conditions give
\begin{equation}
\begin{aligned}
			\eta_j(P)&=
			B_j^{(\mathcal S)}
			\exp\!\left\{
			\xi_j^0(P)+\ii[\alpha_j-\Psi_j(P)]
			\right\}\\ &=B_j^{(\mathcal S)}w,
			\quad j\in\mathcal S.
			\label{eq:complete_residue_condition}
		\end{aligned}
\end{equation}
		All quantities below are evaluated at $P$. To determine $\omega$ and $G$, introduce
		\begin{equation}
			\mathcal A(\zeta)=1+\sum_{j=1}^{N}
			\frac{2\bar\lambda_j f_j}
			{\zeta^2-\bar\lambda_j^{\,2}},\quad
			\mathcal B(\zeta)=\sum_{j=1}^{N}
			\frac{2\zeta g_j}
			{\zeta^2-\lambda_j^2}.
			\label{eq:auxiliary_rational}
		\end{equation}
		The linear equations and the reconstruction quantities
		in Eq.~\eqref{eq:linear} are then expressed as
		\begin{equation}
			\begin{aligned}
				g_j&=\eta_j\mathcal A(\lambda_j),
				& f_j&=-\bar\eta_j\mathcal B(\bar\lambda_j),\\
				\omega&=\mathcal A(0),
				& 2G&=\lim_{\zeta\to\infty}\zeta\mathcal B(\zeta).
			\end{aligned}
			\label{eq:scalar_reconstruction}
		\end{equation}
		Thus only the value of $\mathcal A$ at zero and the
		coefficient of $\zeta^{-1}$ in $\mathcal B$ are needed. Define
$ 	D_{\mathcal S}(\zeta)=\prod_{j=1}^{N}(\zeta^2-\lambda_j^2)$, $\widetilde D_{\mathcal S}(\zeta)=\prod_{j=1}^{N}(\zeta^2-\bar\lambda_j^{\,2})$,
			$\Lambda_{\mathcal S}
			=\prod_{j=1}^{N}\frac{\lambda_j}{\bar\lambda_j} $.
		Clearing the denominators of $\mathcal A(\zeta)$ and $\mathcal B(\zeta)$, we define the polynomial
		\begin{equation}
			p(\zeta)=
			\widetilde D_{\mathcal S}(\zeta)\mathcal A(\zeta)
			-
			\frac{D_{\mathcal S}(\zeta)\mathcal B(\zeta)}
			{w\Lambda_{\mathcal S}^{2}}.
			\label{eq:sync_polynomial_construction}
		\end{equation}
		The first term is even and monic of degree $2N$,
		the second is odd of degree at most $2N-1$.
		Under Eq.~\eqref{eq:complete_residue_condition},
		the two residue relations imply
		$p(\lambda_j)=p(-\bar\lambda_j)=0$,
		as derived in Appendix~\ref{app:sync_construction}.
		These $2N$ distinct zeros determine
		\begin{equation}
			p(\zeta)
			=\prod_{j=1}^{N}
			(\zeta-\lambda_j)(\zeta+\bar\lambda_j).
			\label{eq:sync_polynomial}
		\end{equation}
		Taking the even and odd parts of
		Eq.~\eqref{eq:sync_polynomial_construction} gives
		\begin{equation}
			\begin{aligned}
				\mathcal A(\zeta)=
				\frac{p(\zeta)+p(-\zeta)}
				{2\widetilde D_{\mathcal S}(\zeta)},\quad
				\mathcal B(\zeta)=
				-w\Lambda_{\mathcal S}^{2}
				\frac{p(\zeta)-p(-\zeta)}
				{2D_{\mathcal S}(\zeta)}.
			\end{aligned}
			\label{eq:sync_interpolation}
		\end{equation}
		Appendix~\ref{app:sync_construction} verifies that these
		functions satisfy the residue equations, while
		Appendix~\ref{app:sync_uniqueness} establishes uniqueness
		and hence the invertibility of $A(P)$. Finally,
\[
\begin{aligned}
		p(0)&=\prod_{j=1}^{N}(-\lambda_j\bar\lambda_j),
		\\ p(\zeta)&=\zeta^{2N}
		-2\ii\left(\sum_{j=1}^{N}\nu_j\right)\zeta^{2N-1}
		+\OO(\zeta^{2N-2}).
		\end{aligned}
\]
		Eqs.~\eqref{eq:scalar_reconstruction} and
		\eqref{eq:sync_interpolation} therefore yield
		\begin{equation}
			\omega(P)=\Lambda_{\mathcal S},
			\quad
			G(P)=
			\ii w\Lambda_{\mathcal S}^{2}
			\sum_{j=1}^{N}\nu_j.
			\label{eq:sync_reconstruction_values}
		\end{equation}
		Since $|\Lambda_{\mathcal S}|=1$, the factor $\omega(P)$
		is nonzero. Substitution into Eq.~\eqref{eq:linear}
		gives
		\[
		q_N(P)
		=
		4\ii\Lambda_{\mathcal S}^{-2}
		\left(
		\ii w\Lambda_{\mathcal S}^{2}
		\sum_{j=1}^{N}\nu_j
		\right)
		=
		-4w\sum_{j=1}^{N}\nu_j,
		\]
		which proves Eq.~\eqref{eq:complete_value}.
	\end{proof}
	The synchronized field has phase $\phi_*+\pi$ and amplitude equal to the sum of the individual soliton amplitudes. The same result holds for an isolated subgroup $\mathcal U$ with normalization $B_j^{(\mathcal U)}$, as shown in Appendix~\ref{app:syncproof}.
	\subsection{Multi-point synchronization: Compatibility and error estimates}
	\label{sec:local_value}
	For a single collision point involving all \(N\) solitons, Theorem~\ref{thm:complete_value} gives the exact value of the
	\(N\)-soliton solution at that point. We now consider several collision points within the same \(N\)-soliton solution. At each such point, we determine the contribution of the solitons participating in that collision and estimate the effect of the finite separation between the participating and remaining solitons.
	
	\begin{theorem}[Multi-point synchronization]
		\label{thm:local_value}
		Fix the spectrum and prescribe $M\ge2$ distinct points $P_a=(x_a,t_a)$, participating sets $\mathcal U_a\subseteq\mathcal S$ with $|\mathcal U_a|\ge2$, and phase parameters $\phi_a$. For each event $a$, prescribe a partition $J_a=J_a^-\cup J_a^+$ of $J_a=\mathcal S\setminus\mathcal U_a$.
		
		With the prescribed partitions $J_a^\pm$, each event determines the norming constants of its participating solitons through Eq.~\eqref{eq:multiple_norming_alignment}. These assignments are compatible if and only if Eq.~\eqref{eq:event_compatibility} holds for every pair of distinct events $a,b$ and every $j\in\mathcal U_a\cap\mathcal U_b$. When compatible, they uniquely determine the global norming constants for all $j\in\bigcup_{a=1}^M\mathcal U_a$.
		
		Suppose that the compatibility conditions hold. For each event $a$, there exist constants $C_a$, $\Delta_{0,a}\ge0$ depending only on the spectrum, $\mathcal U_a$, and $J_a^\pm$. Choose nonzero norming constants for the remaining solitons. Suppose that the completed data realize the prescribed partitions $J_a^\pm$ and satisfy $\Delta_a\ge\Delta_{0,a}$ at every event, then $A(P_a)$ is invertible and $\omega(P_a)\ne0$
		for every $a$. Moreover,		
\begin{equation}
\begin{gathered}
			q_N(P_a)
			=-4\ee^{\ii\phi_a}\sum_{j\in\mathcal U_a}\nu_j
			+\mathcal R_a,
			\\ |\mathcal R_a|\le C_a\ee^{-\Delta_a},
			\quad a=1,\ldots,M.
			\label{eq:multiple_collision_values}
		\end{gathered}
\end{equation}
		In particular, the amplitude at each prescribed point satisfies
		\begin{equation}
			\left|\,|q_N(P_a)|-\sum_{j\in\mathcal U_a}a_j\,\right|
			\le C_a\ee^{-\Delta_a},
			\quad a_j=4\nu_j.
			\label{eq:multiple_amplitude_errors}
		\end{equation}
		If $J_a=\varnothing$, then $\mathcal R_a=0$,
		and one may take $C_a=\Delta_{0,a}=0$.
	\end{theorem}
	
	\begin{proof}
		If the $j$th soliton participates in two events, both events
		must prescribe the same $r_j$. Comparing the right-hand sides
		of Eq.~\eqref{eq:multiple_norming_alignment} gives
		Eq.~\eqref{eq:event_compatibility}. Conversely, when these
		equalities hold, any event involving the $j$th soliton
		determines the same $r_j$. This gives the unique assignment
		on $\bigcup_a\mathcal U_a$. Norming constants outside this
		union are not fixed by the alignment equations.
		
		Fix an event $a$ and evaluate all residues at $P_a$.
		For $j\in\mathcal U_a$, Eq.~\eqref{eq:multiple_norming_alignment}
		gives
		\begin{equation}
			\eta_j^{\mathrm{red},a}
			:=\eta_j(P_a)\prod_{\ell\in J_a^+}F_{j\ell}^{-2}
			=B_j^{(\mathcal U_a)}\ee^{\ii\phi_a}.
			\label{eq:multiple_effective_residues}
		\end{equation}
		These are precisely the single-point synchronization data for
		the subgroup $\mathcal U_a$. Its reconstruction is therefore
		regular by Theorem~\ref{thm:complete_value}, and
		\begin{equation}
			q_{\mathcal U_a}^{\mathrm{red}}(P_a)
			=-4\ee^{\ii\phi_a}\sum_{j\in\mathcal U_a}\nu_j.
			\label{eq:multiple_effective_value}
		\end{equation}
		For $J_a=\varnothing$, this is already the full field.
		
		Since $|\eta_\ell(P_a)|
		=|B_\ell^{(\mathcal S)}|\ee^{\xi_\ell^0(P_a)}$, the small
		quantities are $\eta_\ell$ on $J_a^-$ and $\eta_\ell^{-1}$
		on $J_a^+$, both are $\OO(\ee^{-\Delta_a})$ in modulus.
		Keep the participating data fixed and set these small quantities and their conjugates to zero in the residue equations~\eqref{eq:scalar_reconstruction}. On $J_a^-$ this gives $g_{\ell,0}=f_{\ell,0}=0$,
		where the subscript $0$ denotes the limiting system.
		On $J_a^+$, first divide the equations by $\eta_\ell$
		and $\bar\eta_\ell$, respectively:
		\[
		\frac{g_\ell}{\eta_\ell}=\mathcal A(\lambda_\ell),
		\quad
		\frac{f_\ell}{\bar\eta_\ell}=-\mathcal B(\bar\lambda_\ell).
		\]
		The limiting equations on $J_a^+$ thus require
		$\mathcal A_0(\lambda_\ell)=0$ and
		$\mathcal B_0(\bar\lambda_\ell)=0$.
		
		To construct the limiting functions, let
		$\mathcal A_{\mathrm{red}},\mathcal B_{\mathrm{red}}$
		denote the rational functions of the synchronized subgroup
		in Eq.~\eqref{eq:multiple_effective_residues}, and set
		\[
		h(z)=\prod_{\ell\in J_a^+}
		\frac{z-\lambda_\ell^2}{z-\bar\lambda_\ell^{\,2}},
		\quad h_j=h(\lambda_j^2),\quad h_0=h(0).
		\]
		Multiplication by $h(\zeta^2)$ gives $\mathcal A_0$ the
		required zeros at $\pm\lambda_\ell$ and allows poles at
		$\pm\bar\lambda_\ell$. For $\mathcal B_0$ the roles of
		these points are reversed. Accordingly, write
		\[
		\mathcal A_0(\zeta)
		=h(\zeta^2)\mathcal A_{\mathrm{red}}(\zeta),
		\quad
		\mathcal B_0(\zeta)
		=\frac{c}{h(\zeta^2)}\mathcal B_{\mathrm{red}}(\zeta).
		\]
		The normalization $\mathcal A_0(\infty)=1$ is preserved
		because $h(\infty)=1$. To determine $c$, consider the
		residue of $\mathcal B_0$ at a participating pole
		$\lambda_j$. It must satisfy
\[
\begin{gathered}
		g_{j,0}
		=\frac{c}{h_j}g_j^{\mathrm{red}}
		=\frac{c}{h_j}\eta_j^{\mathrm{red},a}
		\mathcal A_{\mathrm{red}}(\lambda_j),
		\\ g_{j,0}
		=\eta_j(P_a)h_j\mathcal A_{\mathrm{red}}(\lambda_j).
		\end{gathered}
\]
		The coefficients agree for all $j\in\mathcal U_a$ with
		the same choice $c=h_0^2$, since
		\[
		\frac{h_j}{h_0}=\prod_{\ell\in J_a^+}F_{j\ell}^{-1},
		\quad
		\eta_j^{\mathrm{red},a}
		=\eta_j(P_a)\left(\frac{h_j}{h_0}\right)^2 .
		\]
		The conjugate residue relation follows from
		$h(\bar\lambda_j^{\,2})=1/\bar h_j$ and $|h_0|=1$.
		The transformation is reversible: dividing $\mathcal A_0$
		by $h(\zeta^2)$ and multiplying $\mathcal B_0$ by
		$h(\zeta^2)/h_0^2$ removes the poles associated with
		$J_a^+$ and recovers the subgroup equations.
		Thus the unique subgroup solution determines the unique
		solution of the limiting system.
		
		It remains to identify the physical field. By
		Eq.~\eqref{eq:scalar_reconstruction}, $\omega$ is obtained
		at $\zeta=0$ and $G$ from the coefficient of $\zeta^{-1}$
		at infinity. Hence
\[
\begin{gathered}
		\omega_0=h_0\omega_{\mathrm{red}},
		\quad G_0=h_0^2G_{\mathrm{red}},
		\\ 4\ii\omega_0^{-2}G_0
		=4\ii\omega_{\mathrm{red}}^{-2}G_{\mathrm{red}}
		=q_{\mathcal U_a}^{\mathrm{red}}(P_a).
		\end{gathered}
\]
		In particular, $\omega_0\ne0$. The factor $h_0^2$ fixed by
		the residue equations is exactly the factor needed for the
		two reconstructions to give the same complex field.
		
		For finite $\Delta_a$, write the normalized residue system
		as $\widehat H y=\widehat d$ and its limit as $H_0y_0=d_0$.
		The row estimates above give
		\[
		\|\widehat H-H_0\|+\|\widehat d-d_0\|
		=\OO(\ee^{-\Delta_a}).
		\]
		Since $H_0$ is invertible, $\widehat H^{-1}$ remains bounded
		for sufficiently large $\Delta_a$. Subtracting the two
		systems gives
		\[
		y-y_0
		=\widehat H^{-1}
		\bigl[(\widehat d-d_0)-(\widehat H-H_0)y_0\bigr]
		=\OO(\ee^{-\Delta_a}).
		\]
		The row normalization is invertible, so the original
		residue matrix $A(P_a)$ is also nonsingular, as shown in
		Appendix~\ref{app:reduction}. Both $G-G_0$ and
		$\omega-\omega_0$ are $\OO(\ee^{-\Delta_a})$.
		Since $\omega_0\ne0$, substitution into
		$q_N=4\ii\omega^{-2}G$ yields
		\begin{equation}
			\left|q_N(P_a)-q_{\mathcal U_a}^{\mathrm{red}}(P_a)\right|
			\le C_a\ee^{-\Delta_a},
			\quad \Delta_a\ge\Delta_{0,a}.
			\label{eq:multiple_reduction_error}
		\end{equation}
		Appendix~\ref{app:localerror} gives the constants and proves their uniformity in the event coordinates and phases. Combining Eqs.~\eqref{eq:multiple_effective_value} and
		\eqref{eq:multiple_reduction_error} proves
		Eq.~\eqref{eq:multiple_collision_values}, the reverse
		triangle inequality gives Eq.~\eqref{eq:multiple_amplitude_errors}.
		Since $a$ was arbitrary, the estimates hold at all prescribed
		points for the same solution $q_N$.
	\end{proof}
	
	The leading amplitude at $P_a$ involves only the eigenvalues
	of the participating solitons. The remaining eigenvalues
	nevertheless enter the norming constants required for
	synchronization through Eq.~\eqref{eq:multiple_norming_alignment}.
	These spectral factors remain in the synchronization conditions as the separation increases, whereas the error in Eq.~\eqref{eq:multiple_reduction_error} decays.
	
	\section{Spatial concentration and spectral broadening}
	\label{sec:numerics}
	We compare transient focusing and spectral broadening in two synchronized collision configurations for each of two discrete spectra. For each spectrum, the two three-soliton solutions differ only in their norming constants. Configuration A describes single-point synchronization of all three solitons, whereas configuration B describes three pairwise synchronized collisions at distinct space-time points.

	\subsection{Construction at fixed discrete eigenvalues}
	\label{sec:comparison_construction}
	
	For the main example, we choose three eigenvalues with unequal
	single-soliton amplitudes and refer to this set as spectrum I:
	\begin{equation}
		\lambda_1=\frac{1+\ii}{2},\quad
		\lambda_2=\frac{3+5\ii}{8},\quad
		\lambda_3=\frac{5+3\ii}{8}.
		\label{eq:spec}
	\end{equation}
	The single-soliton solution \eqref{eq:single} and the kinematic
	relations \eqref{eq:kinematics} give
	\begin{equation}
		\begin{aligned}
			(a_1,a_2,a_3)&=\left(2,\frac52,\frac32\right),\\
			(v_1,v_2,v_3)&=(0,1,-1),\\
			(\kappa_1,\kappa_2,\kappa_3)&=
			\left(1,\frac{15}{16},\frac{15}{16}\right).
		\end{aligned}
		\label{eq:iv_kinematic_values}
	\end{equation}
	Thus the first soliton is stationary, while the other two propagate
	with equal and opposite velocities. The single-soliton mass is $8\arg\lambda_j$, so both configurations
	have total mass $\mathcal M=8\sum_{j=1}^3\arg\lambda_j=6\pi$.
	
	We label a collision by its participating indices: $123$ denotes
	the three-soliton collision, and $ij$ denotes a collision of the
	$i$th and $j$th solitons at $P_{ij}=(x_{ij},t_{ij})$.
	For configuration A, the choice $s_j=\alpha_j=0$ satisfies
	Eq.~\eqref{eq:global_norming_choice} at the origin with
	$\phi_*=0$. Theorem~\ref{thm:complete_value} then gives
	\begin{equation}
		q_A(0,0)=-6.
		\label{eq:iv_complete_value}
	\end{equation}
	
	For configuration B, we require the order $12$, $23$, $13$ and
	place the $23$ collision at $P_{23}=(0,0)$.
	At each pairwise collision, the remaining soliton is the spectator.
	Its partition is determined by the sign of
	$\xi_\ell^0(P)=s_\ell+\kappa_\ell(x-v_\ell t)$, as in
	Eq.~\eqref{eq:event_separation}. Since $\kappa_\ell>0$, a
	positive sign places the event to the right of the spectator's
	reference center, and a negative sign places it to the left.
	We choose
	\begin{equation}
		\begin{gathered}
			\xi_3^0(P_{12})<0,\quad \xi_1^0(P_{23})>0,\quad \xi_2^0(P_{13})<0.
		\end{gathered}
		\label{eq:iv_partitions}
	\end{equation}
	The effective parameters in Eq.~\eqref{eq:local_coordinate_interface}
	therefore contain $-\rho_{j\ell},-\varphi_{j\ell}$ for a positive
	spectator coordinate and $+\rho_{j\ell},+\varphi_{j\ell}$ for a
	negative one. Here $\rho_{j\ell}$ and $\varphi_{j\ell}$ are the
	logarithmic modulus and phase of $F_{j\ell}$ in Eq.~\eqref{eq:F}.
	For the numerical constructions, we fix
	$\varphi_{j\ell}=\operatorname{Arg}F_{j\ell}\in(-\pi,\pi]$.
	
	At $P_{23}$, Eq.~\eqref{eq:local_coordinate_alignment} gives
	$s_2-\rho_{21}=s_3-\rho_{31}=0$. Hence
	\begin{equation}
		s_2=\rho_{21},\quad s_3=\rho_{31},\quad s_1=y,
		\label{eq:anchor}
	\end{equation}
	leaving one real position parameter $y>0$.
	At the $12$ collision, the same center conditions become
	\begin{equation}
		x=-\frac{y+\rho_{13}}{\kappa_1}
		=v_2t-\frac{s_2+\rho_{23}}{\kappa_2}.
		\label{eq:iv_pair_centers}
	\end{equation}
	Solving this intersection and the corresponding one for the $13$
	collision gives
	\begin{equation}
		\begin{aligned}
			x_{12}&=-\frac{y+\rho_{13}}{\kappa_1},\quad
			t_{12}=\frac{x_{12}+(s_2+\rho_{23})/\kappa_2}{v_2},\\
			x_{13}&=-\frac{y+\rho_{12}}{\kappa_1},\quad
			t_{13}=\frac{x_{13}+(s_3+\rho_{32})/\kappa_3}{v_3}.
		\end{aligned}
		\label{eq:iv_pair_coordinates}
	\end{equation}
	Both event points depend affinely on $y$.
	
	The phase conditions in Eq.~\eqref{eq:local_coordinate_alignment}
	must also hold for the same three constants $\alpha_j$.
	Subtracting the two participating phase equations at each event
	eliminates its common phase and gives
	\begin{equation}
		\begin{aligned}
			\alpha_1-\alpha_2&\equiv Q_{12}(y),\\
			\alpha_2-\alpha_3&\equiv Q_{23},\\
			\alpha_1-\alpha_3&\equiv Q_{13}(y)
			\pmod{2\pi},
		\end{aligned}
		\label{eq:iv_phase_differences}
	\end{equation}
	where
	\begin{equation}
		\begin{aligned}
			&Q_{23}=\varphi_{21}-\varphi_{31},\\
			&Q_{12}(y)=\Psi_1(P_{12})-\Psi_2(P_{12})-\varphi_{13}+\varphi_{23},\\
			&Q_{13}(y)=\Psi_1(P_{13})-\Psi_3(P_{13})-\varphi_{12}+\varphi_{32}.
		\end{aligned}
		\label{eq:iv_phase_requirements}
	\end{equation}
	The spectator corrections in these expressions follow directly
	from Eq.~\eqref{eq:local_coordinate_interface}.
	Since $\alpha_1-\alpha_3=(\alpha_1-\alpha_2)+(\alpha_2-\alpha_3)$,
	the three requirements are compatible precisely when
	\begin{equation}
		Q_{13}(y)-Q_{12}(y)-Q_{23}=2\pi m,\quad m\in\mathbb Z.
		\label{eq:branch_cycle}
	\end{equation}
	
	To solve this condition, rewrite Eq.~\eqref{eq:kinematics} as
	\begin{equation}
		\Psi_j(x,t)=-\frac{v_j}{2}x+
		\left(\frac{v_j^2}{4}-\kappa_j^2\right)t.
		\label{eq:iv_carrier}
	\end{equation}
	The event coordinates are affine in $y$, so substitution into
	Eq.~\eqref{eq:iv_phase_requirements} gives
	\begin{equation}
		\begin{aligned}
			Q_{13}(y)-Q_{12}(y)-Q_{23}&=c_0+c_1y,\\
		Q_{13}(0)-Q_{12}(0)-Q_{23}&=c_0.
		\end{aligned}
		\label{eq:branch_affine}
	\end{equation}
	For spectrum I, Eq.~\eqref{eq:iv_pair_coordinates} yields
	$x'_{12}=x'_{13}=-1$, $t'_{12}=-1$, and $t'_{13}=1$, where a
	prime denotes differentiation with respect to $y$.
	Using Eq.~\eqref{eq:iv_carrier}, we obtain
	\begin{equation}
		Q'_{12}=-\frac{33}{256},\quad
		Q'_{13}=\frac{33}{256},\quad c_1=\frac{33}{128}.
		\label{eq:iv_slope_value}
	\end{equation}
	The compatible positions are consequently
	\begin{equation}
		y_m=\frac{2\pi m-c_0}{c_1}.
		\label{eq:branch}
	\end{equation}
	Choosing $\alpha_2=0$, $\alpha_1\equiv Q_{12}(y_m)$, and
	$\alpha_3\equiv-Q_{23}$ satisfies all three phase conditions. The candidate branches must also satisfy the partition conditions \eqref{eq:iv_partitions}, the prescribed temporal order, and the separation condition in Theorem~\ref{thm:local_value}. The construction for arbitrary distinct soliton velocities, including the phase branches and the conditions on temporal order and spectator separation, is given in Appendix~\ref{app:compatibility_construction}.
	
\begin{figure*}[tp]
	\centering  
	\KNpanel{.50}{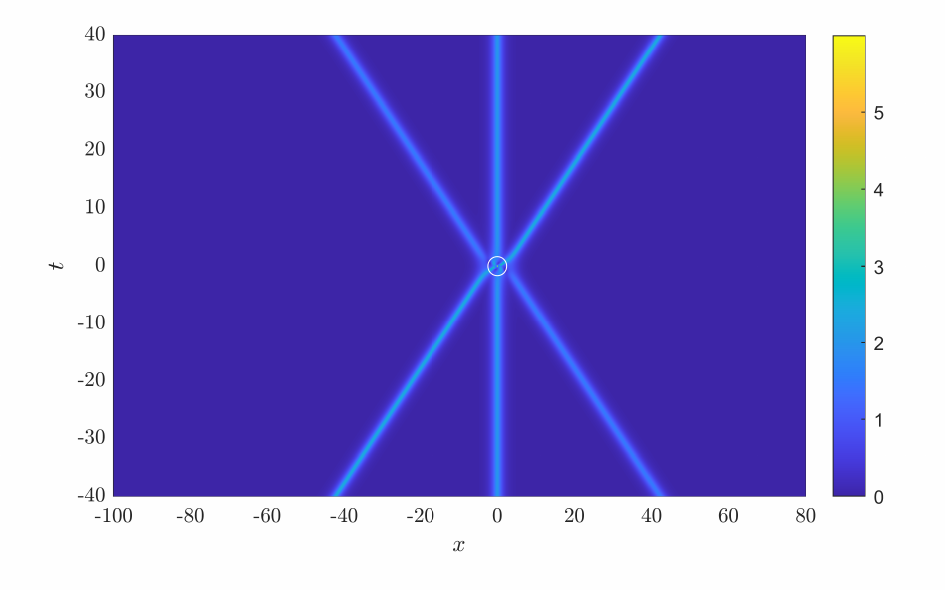}{a}{Configuration A}\hspace{0pt}%
	\KNpanel{.50}{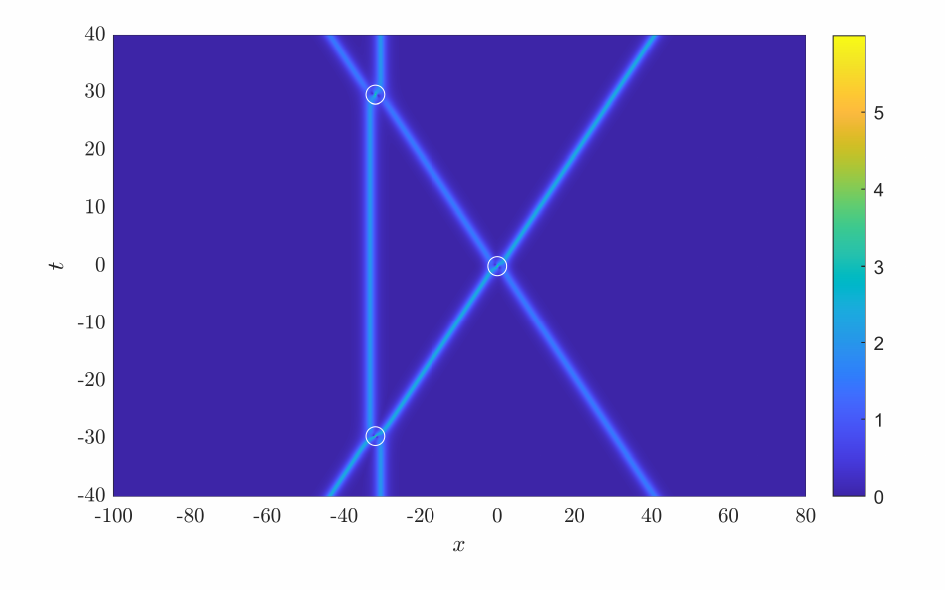}{b}{Configuration B}\par\vspace{0pt}
	\KNpanel{.50}{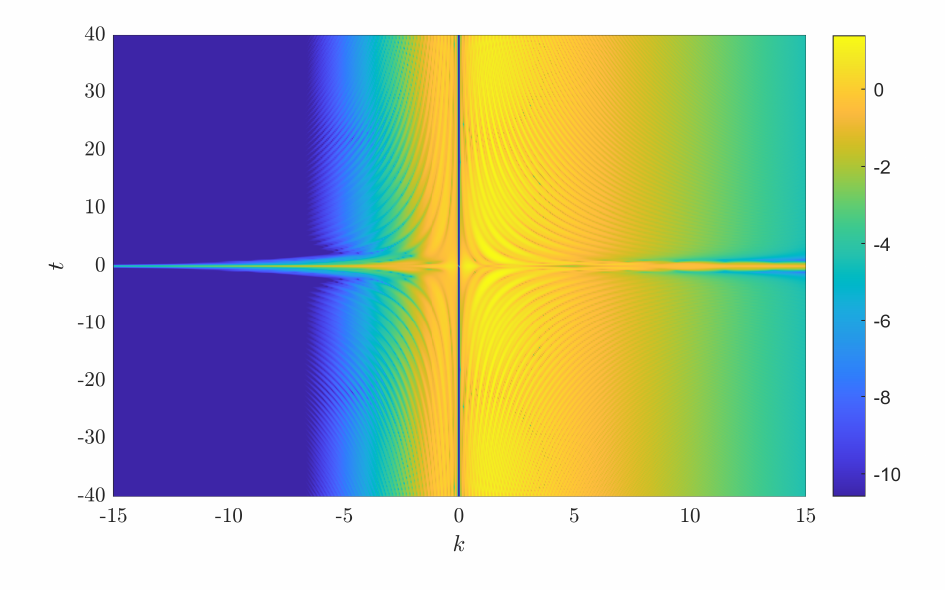}{c}{Configuration A}\hspace{0pt}%
	\KNpanel{.50}{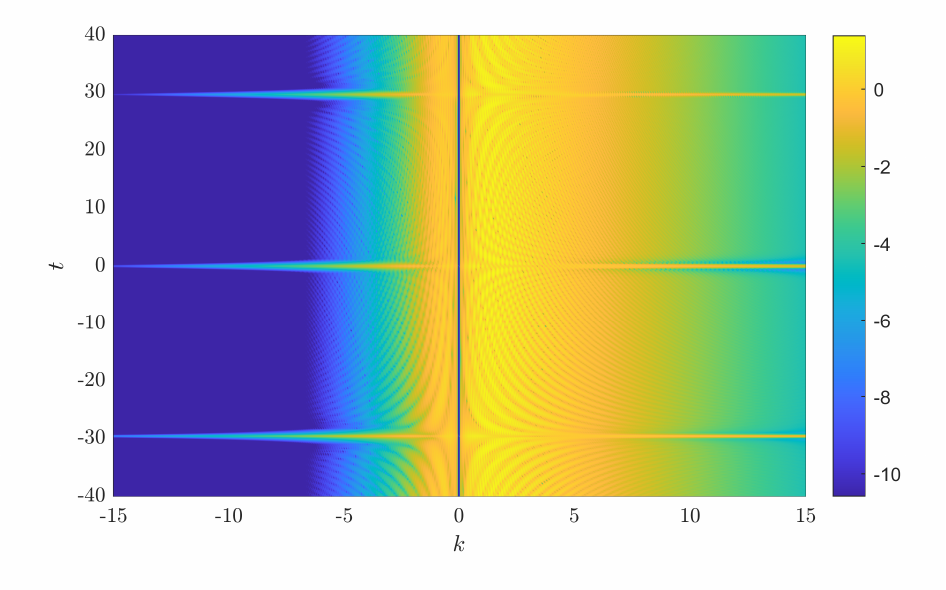}{d}{Configuration B}
	\caption{Space--time amplitude profiles and Fourier power spectra for the two collision configurations. (a), (b) Amplitude $|q(x,t)|$ for the single-point and pairwise collisions, respectively. (c), (d) Corresponding Fourier power spectra on a base-10 logarithmic scale.}
	\label{fig:fields}
\end{figure*}

\begin{figure*}[tp]
		\centering
		\KNpanel{.49}{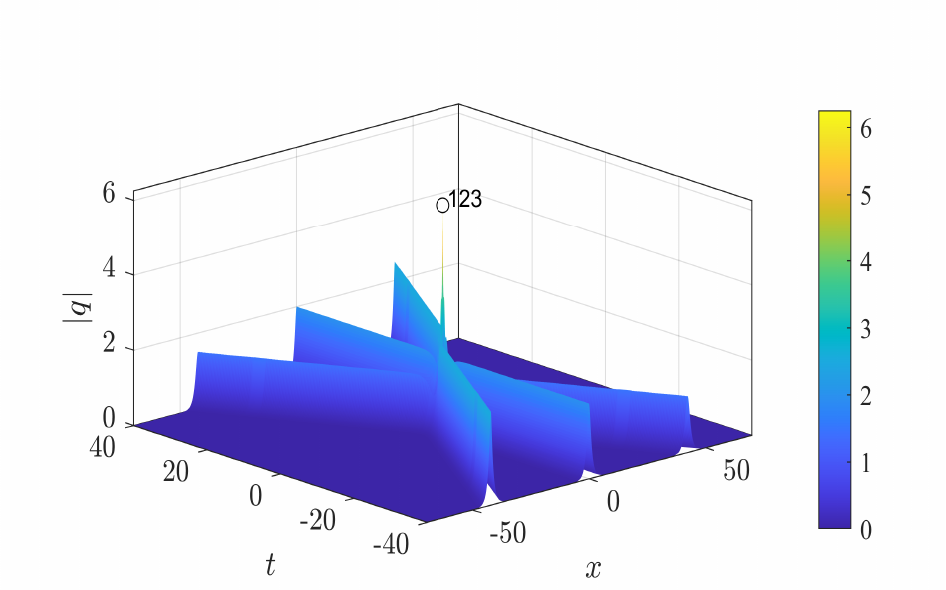}{a}{Configuration A}\hspace{0pt}%
		\KNpanel{.49}{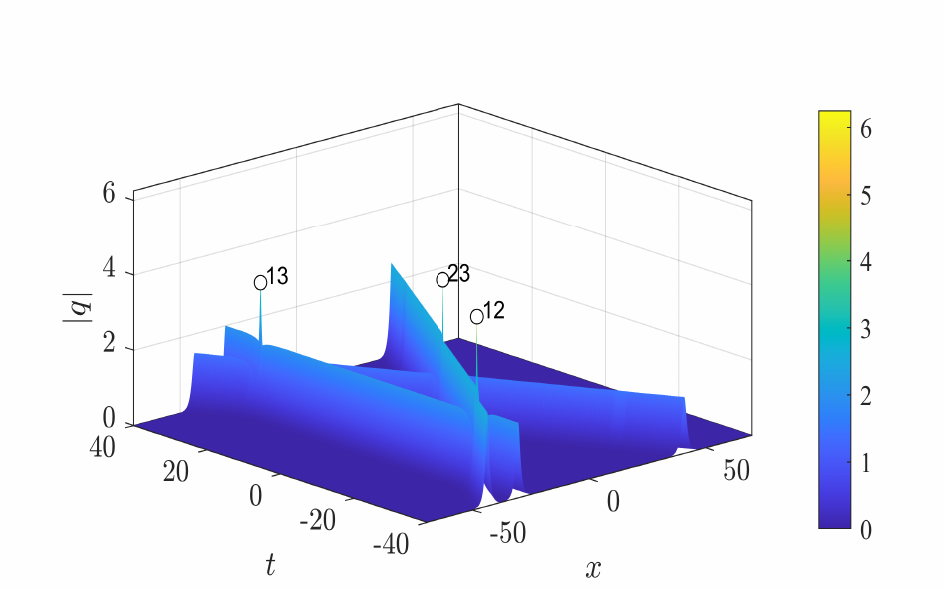}{b}{Configuration B}
		\caption{Three-dimensional plots of $|q(x,t)|$ for configurations A and B with spectrum I.}
		\label{fig:global3d}
	\end{figure*}

	We use the $m=1$ branch below. Its parameters are specified exactly by
	\begin{equation}
		\begin{aligned}
			s_{1,B}&=\frac{128}{33}(2\pi-c_0),\\
			s_{2,B}&=\log|F_{21}|,\quad s_{3,B}=\log|F_{31}|,\\
			\alpha_{1,B}&=\operatorname{Arg}\!\left(\ee^{\ii Q_{12}(y_1)}\right),\\
			\alpha_{2,B}&=0,\quad
			\alpha_{3,B}=\operatorname{Arg}\!\left(\ee^{-\ii Q_{23}}\right).
		\end{aligned}
		\label{eq:paramsB}
	\end{equation}
	Eqs.~\eqref{eq:F}, \eqref{eq:iv_pair_coordinates},
	\eqref{eq:iv_phase_requirements}, and \eqref{eq:branch_affine}
	determine every quantity on the right from the eigenvalues.
	Here $\boldsymbol s_B=(s_{1,B},s_{2,B},s_{3,B})$ and
	$\boldsymbol\alpha_B=(\alpha_{1,B},\alpha_{2,B},\alpha_{3,B})$.
	The norming constants then follow from
	Eq.~\eqref{eq:explicitresidue}, equivalently
	$r_j=B_j^{(\mathcal S)}\ee^{s_j+\ii\alpha_j}$.
	Figures~\ref{fig:fields} and \ref{fig:global3d} show the resulting collision configurations.
	
	\subsection{Spatial and spectral diagnostics}
	\label{sec:metrics}
	To characterize spatial concentration, we use the maximum amplitude, the inverse participation ratio (IPR)~\cite{Evers2008,Li2022}, and the local mass fraction~\cite{Ernst2010} within a spatial interval centered at each prescribed collision point:
	\begin{equation}
		\begin{aligned}
			A_{\max}(t)&=\max_x|q(x,t)|,\\
			\operatorname{IPR}(t)&=\frac{1}{\mathcal M^2}
			\int_{\R}|q(x,t)|^4\,dx,\\
			C_L^{(a)}(t)&=\frac{1}{\mathcal M}
			\int_{x_a-L}^{x_a+L}|q(x,t)|^2\,dx.
		\end{aligned}
		\label{eq:spatialmetrics}
	\end{equation}
	Here $\mathcal M=\int_{\R}|q|^2dx$ is the conserved mass and
	$x_a$ is the event position. At fixed mass, a larger IPR indicates stronger concentration. The same half-width $L$ is used for all local mass fractions. We also measure the full width at half maximum (FWHM) of the intensity peak.
	
	The spatial Fourier transform of $q(x,t)$ and the corresponding power spectrum are defined by
	\begin{equation}
		\begin{aligned}
			\widehat q(k,t)&=\frac{1}{\sqrt{2\pi}}
			\int_{\R}q(x,t)\ee^{\ii kx}\,dx,\\
			S(k,t)&=|\widehat q(k,t)|^2.
		\end{aligned}
		\label{eq:fourier}
	\end{equation}
	We characterize the Fourier spectrum using spectral centroid, variance, and skewness~\cite{Karjanto2022,McAllister2023}:
	\begin{equation}
		\begin{aligned}
			k_c&=\frac{\int kS\,dk}{\int S\,dk},\\
			\sigma_k^2&=\frac{\int(k-k_c)^2S\,dk}{\int S\,dk},\\
			\gamma_k&=\frac{\int(k-k_c)^3S\,dk}
			{\sigma_k^3\int S\,dk}.
		\end{aligned}
		\label{eq:moments}
	\end{equation}
	All integrals are over $\R$, and $\sigma_k$ denotes the root-mean-square spectral width. The Fourier spectrum evolves during a collision even though the discrete eigenvalues of the Kaup--Newell spectral problem remain fixed.
	
	To separate amplitude and phase effects, write
	$q=\sqrt{\rho}\,\ee^{\ii\phi}$ with $\rho=|q|^2$.
	The local chirp is $C=\phi_x$ wherever $q\ne0$, and
	$\mathcal J=\operatorname{Im}(\bar q q_x)=\rho C$.
	Using Parseval's identity and the Fourier differentiation property, we express the first and second moments of the normalized power spectrum $S/\mathcal M$ in terms of the spatial field
	\begin{equation}
		\begin{aligned}
			k_c&=-\frac{1}{\mathcal M}\int_{\R}\mathcal J\,dx,\\
			\frac{\int_{\R}k^2S\,dk}{\mathcal M}
			&=\frac{1}{\mathcal M}\int_{\R}|q_x|^2\,dx.
		\end{aligned}
		\label{eq:iv_parseval}
	\end{equation}
	Combining these relations with
	$|q_x|^2=(\partial_x\sqrt{\rho})^2+\rho C^2$ yields
	\begin{equation}
		\begin{aligned}
			\sigma_k^2&=V_A+V_C,\quad
			V_A=\frac{1}{\mathcal M}
			\int_{\R}(\partial_x\sqrt{\rho})^2\,dx,\\
			V_C&=\frac{1}{\mathcal M}
			\int_{\R}\rho(C-\overline C)^2\,dx,\quad
			\overline C=\frac{1}{\mathcal M}\int_{\R}\mathcal J\,dx.
		\end{aligned}
		\label{eq:decomp}
	\end{equation}
	Thus $V_A$ measures the amplitude-gradient contribution and
	$V_C$ is the intensity-weighted chirp variance.
	
	The centroid is also related to concentration through
	\begin{equation}
		\begin{aligned}
			k_c(t)&=\frac{\mathcal M}{2}\operatorname{IPR}(t)
			-\frac{\mathcal K}{\mathcal M},\\
			\mathcal K&=\int_{\R}\mathcal J\,dx+
			\frac12\int_{\R}\rho^2\,dx.
		\end{aligned}
		\label{eq:centroidipr}
	\end{equation}
	The quantity $\mathcal K$ is conserved by Eq.~\eqref{eq:kn},
	the derivation is given in Appendix~\ref{app:diagnosticidentities}.
	This identity fixes the relation between the centroid and IPR
	curves for each solution.
	
	For local spectra, define $\chi=x-x_a$ and
	$t_{\mathrm{loc}}=t-t_a$, and use the same Gaussian window
	$W_\sigma(\chi)=\exp[-\chi^2/(2\sigma^2)]$ at every event:
	\begin{equation}
		\begin{aligned}
			q_a(\chi,t_{\mathrm{loc}})&=q_N(x_a+\chi,t_a+t_{\mathrm{loc}}),\\
			S_\sigma^{(a)}(k,t_{\mathrm{loc}})
			&=\left|\mathcal F_\chi[W_\sigma q_a](k,t_{\mathrm{loc}})\right|^2.
		\end{aligned}
		\label{eq:local_window_spectrum}
	\end{equation}
	Applying Eq.~\eqref{eq:moments} to this power spectrum defines
	the local width $\sigma_{k,\sigma}^{(a)}$.
	
	The fields are evaluated from the exact three-soliton reconstruction
	\eqref{eq:linear}. Full-field moments use the untapered field.
	The spatial interval is $[-100,80)$, with spacing $0.025$,
	event-time moments use spacing $0.0125$.
	The time interval is $[-40,40]$ for spectrum I and $[-69,70]$
	for the equal-amplitude example below. The time step is $0.25$,
	refined to $0.02$ near the events. The recorded relative mass
	errors are below $4.1\times10^{-11}$ for both spectra.
	
	\subsection{Collision geometry and finite-separation effects}
	\label{sec:event_validation}
	
	Table~\ref{tab:events} lists the event coordinates and local
	concentration measures for spectrum I. The pairwise events obey
	$t_{12}<t_{23}<t_{13}$. Their spectator coordinates are
	\begin{equation}
		\begin{aligned}
			\xi_3^0(P_{12})&\simeq-56.26129,\\
			\xi_1^0(P_{23})&\simeq 30.49997,\\
			\xi_2^0(P_{13})&\simeq-56.26129.
		\end{aligned}
		\label{eq:iv_separation_values}
	\end{equation}
	These values realize Eq.~\eqref{eq:iv_partitions} and give a
	minimum reference separation of $30.49997$.
	
	\begin{table}[t]
		\caption{Event coordinates and local concentration for spectrum I.
			Event $123$ belongs to configuration A, the pairwise events belong
			to configuration B. Local mass fractions use $L=1$.}
		\label{tab:events}
		\centering
		\setlength{\tabcolsep}{3pt}
		\begin{tabular}{crrrrr}
			\toprule
			Event & $x_a$ & $t_a$ & $|q(P_a)|$ & FWHM & $C_1^{(a)}$\\
			\midrule
			123 & 0 & 0 & 6.0000 & 0.17260 & 0.61241\\
			12 & -31.87900 & -29.60401 & 4.5000 & 0.30786 & 0.46042\\
			23 & 0 & 0 & 4.0000 & 0.37551 & 0.42060\\
			13 & -31.87900 & 29.60401 & 3.5000 & 0.45400 & 0.36558\\
			\bottomrule
		\end{tabular}
	\end{table}
	
	The amplitude at the three-soliton collision is exactly $6$.
	The leading pairwise amplitudes are $9/2$, $4$, and $7/2$,
	respectively, in agreement with the full-field values at the
	precision shown.
	
	To quantify finite-separation effects, we evaluate the branches
	$m=0,1,2$ using the absolute and relative amplitude deviations
	\begin{equation}
		\begin{aligned}
			d_{ij}&=\left||q_N(P_{ij})|-(a_i+a_j)\right|,\\
			\varepsilon_{ij}&=\frac{d_{ij}}{a_i+a_j},
			\quad ij\in\{12,23,13\}.
		\end{aligned}
		\label{eq:iv_branch_errors}
	\end{equation}
	For spectator $\ell$, the separation is
	$\Delta_{ij}=|s_\ell+\kappa_\ell(x_{ij}-v_\ell t_{ij})|$.
	Table~\ref{tab:iv_branches} compares the minimum separation
	with the largest deviations over the three events.
	
	\begin{table}[t]
		\caption{Finite-separation test for spectrum I. Extrema are taken
			over the three pairwise events. Field values were evaluated at
			200-digit precision and checked at 260-digit precision.}
		\label{tab:iv_branches}
		\centering
		\setlength{\tabcolsep}{4pt}
		\begin{tabular}{crrr}
			\toprule
			$m$ & $\min\Delta_{ij}$ & $\max d_{ij}$ & $\max\varepsilon_{ij}$\\
			\midrule
			0 & 6.12883 & $6.58668\times10^{-3}$ & $1.64667\times10^{-3}$\\
			1 & 30.49997 & $1.13517\times10^{-13}$ & $2.83793\times10^{-14}$\\
			2 & 54.87111 & $2.95671\times10^{-24}$ & $7.39178\times10^{-25}$\\
			\bottomrule
		\end{tabular}
	\end{table}
	
	All three branches satisfy the chosen partitions and temporal
	order. Increasing separation brings the full-field amplitudes
	closer to the synchronized two-soliton values, consistent with
	Eq.~\eqref{eq:multiple_amplitude_errors}. For the $m=1$ branch
	used below, the corrections are negligible at the precision
	of Table~\ref{tab:events}.
	
	\subsection{Transient concentration and spectral broadening}
	\label{sec:global_results}
	
\begin{figure*}[tp]
	\centering
	\KNpanel{.40}{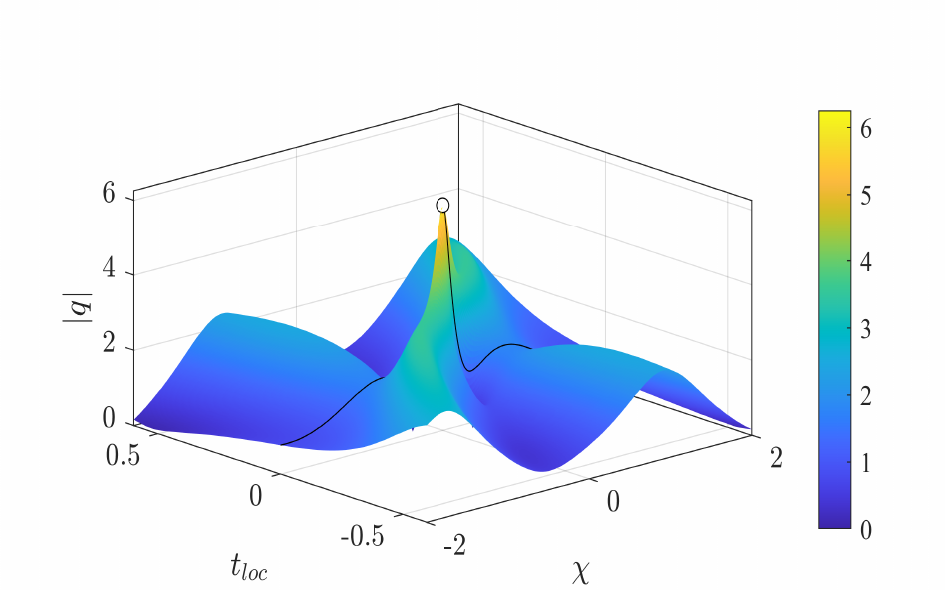}{a}{Event $123$}\hspace{4pt}%
	\KNpanel{.40}{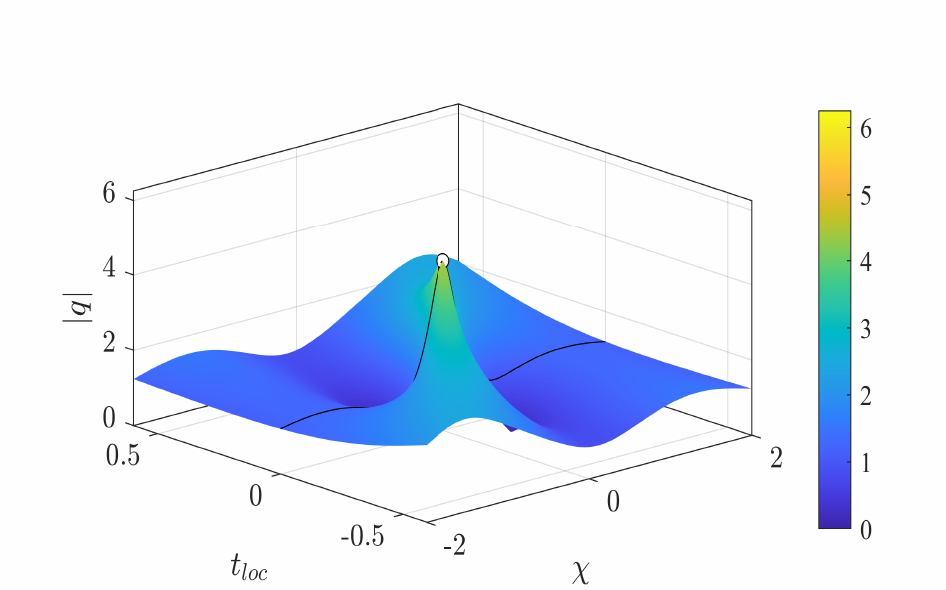}{b}{Event $12$}\par\vspace{2pt}
	\KNpanel{.40}{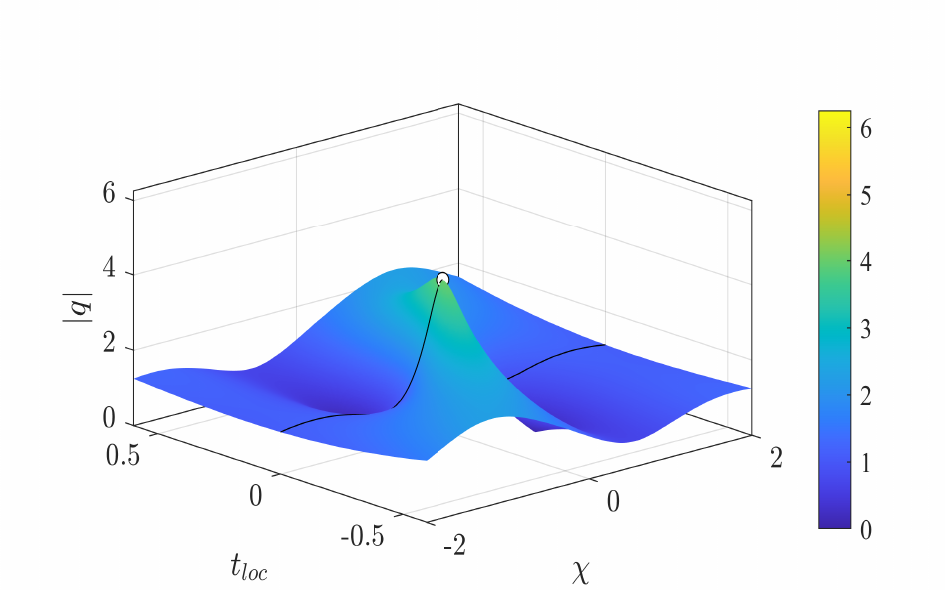}{c}{Event $23$}\hspace{4pt}%
	\KNpanel{.40}{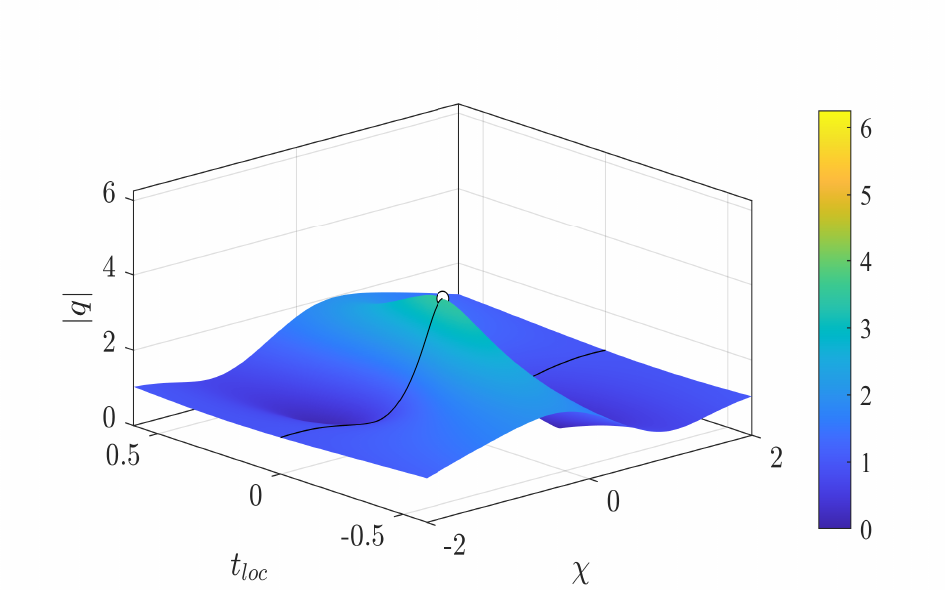}{d}{Event $13$}
	\caption{Local space--time amplitude profiles for spectrum I.
		(a) Single-point three-soliton collision.
		(b)--(d) Pairwise collisions 12, 23, and 13, respectively.
		Circles mark the synchronization points.}
		\label{fig:local3d}
\end{figure*}

	Figure~\ref{fig:local3d} shows the local amplitude profiles around the four collision events. Table I shows that single-point synchronization of all three solitons produces the narrowest intensity peak and the largest local mass fraction.
	
\begin{figure*}[tp]
	\centering
	\KNpanel{.3}{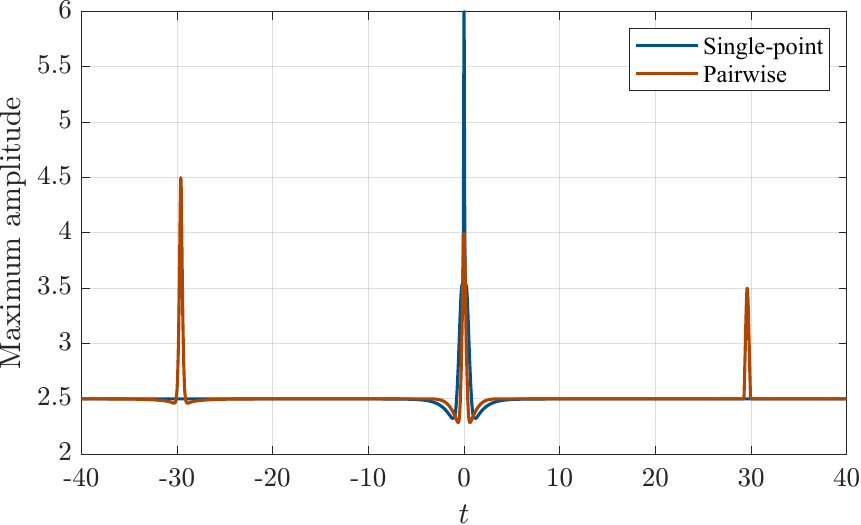}{a}{Maximum amplitude}\hspace{4pt}%
	\KNpanel{.3}{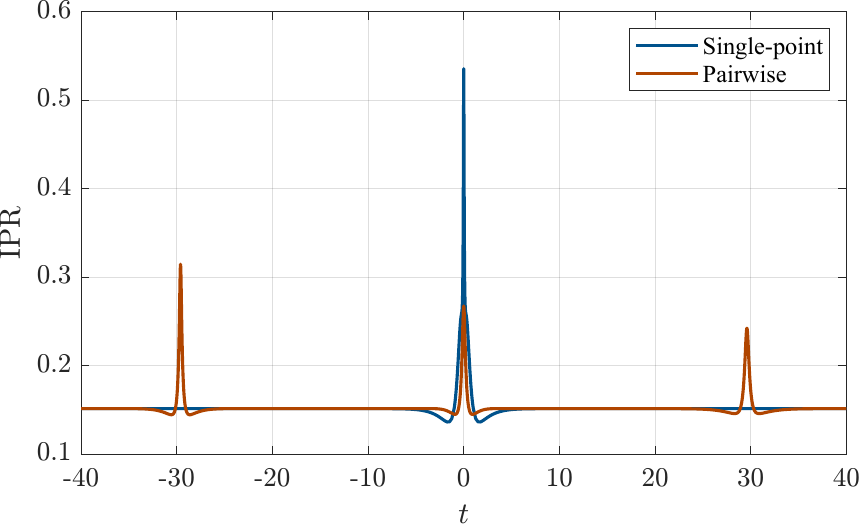}{b}{IPR}\hspace{4pt}%
	\KNpanel{.3}{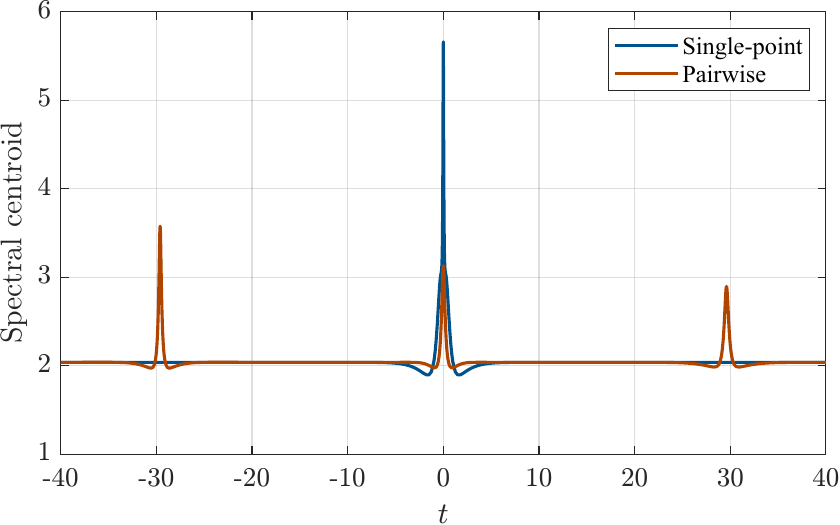}{c}{Spectral centroid}\par\vspace{2pt}
	\KNpanel{.3}{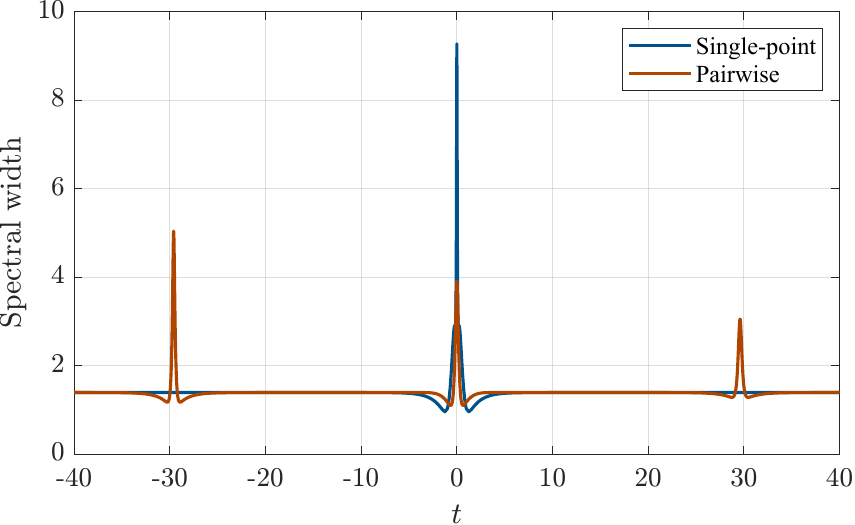}{d}{Spectral width}\hspace{4pt}%
	\KNpanel{.3}{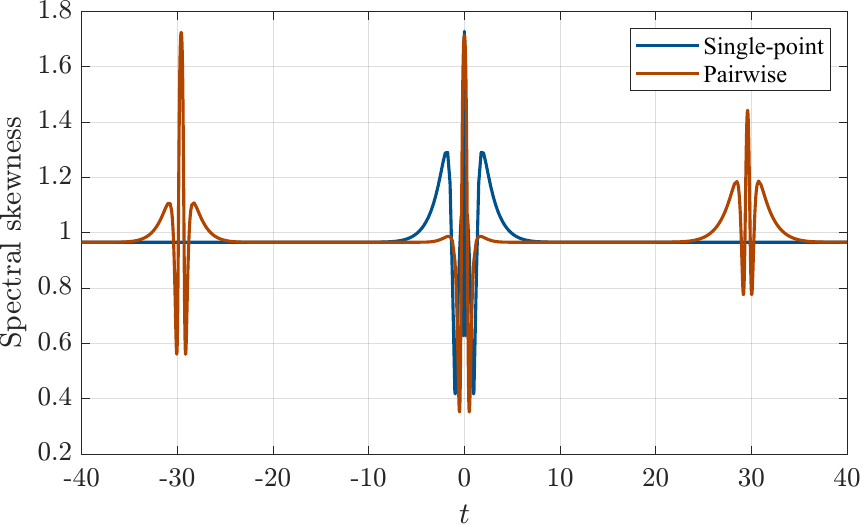}{e}{Spectral skewness}\hspace{4pt}%
	\KNpanel{.3}{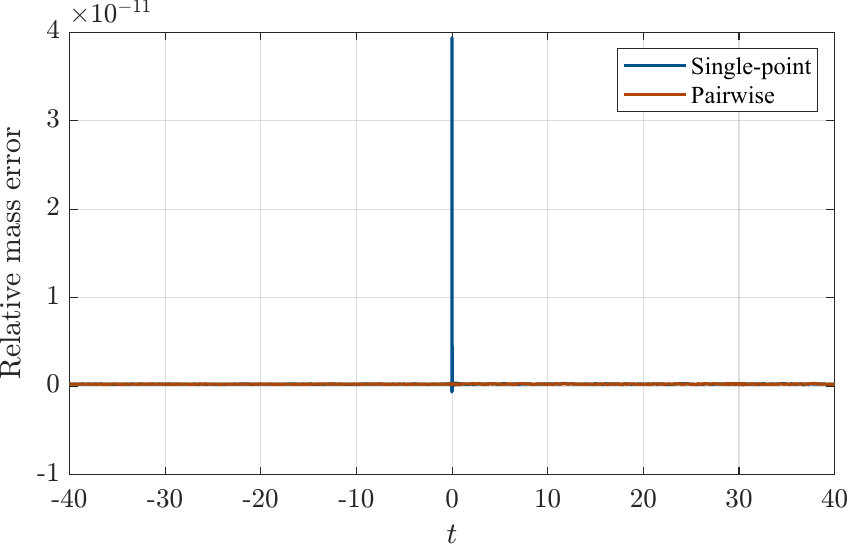}{f}{Relative mass error}
	\caption{Full-field diagnostics for configurations A and B with spectrum I.}
	\label{fig:metrics}
\end{figure*}

The full-field diagnostics in Fig.~\ref{fig:metrics} show one
concentration event at $t=0$ in configuration A and three
separated enhancements in configuration B. The $12$ collision
is the strongest pairwise event.

	\begin{table}[t]
		\caption{Full-field diagnostics at the collision times for spectrum I.
			All integrals include the complete three-soliton field.}
		\label{tab:moments}
		\centering
		\setlength{\tabcolsep}{3pt}
		\begin{tabular}{crrrrr}
			\toprule
			Event & IPR & $\sigma_k$ & $\gamma_k$ & $V_A$ & $V_C$\\
			\midrule
			123 & 0.53554 & 9.26971 & 1.72818 & 9.82638 & 76.10118\\
			12 & 0.31463 & 5.04060 & 1.72460 & 3.20372 & 22.20393\\
			23 & 0.26739 & 3.91195 & 1.71300 & 2.22963 & 13.07375\\
			13 & 0.24237 & 3.05347 & 1.44318 & 1.66745 & 7.65621\\
			\bottomrule
		\end{tabular}
	\end{table}
	
	The IPR and spectral width at event $123$ are approximately
	$1.702$ and $1.839$ times their values at event $12$
	(Table~\ref{tab:moments}). Since the two configurations have the
	same eigenvalues and mass, these differences arise from the
	collision arrangements selected by the norming constants.
	
\begin{figure*}[tp]
		\centering
		\KNpanel{.45}{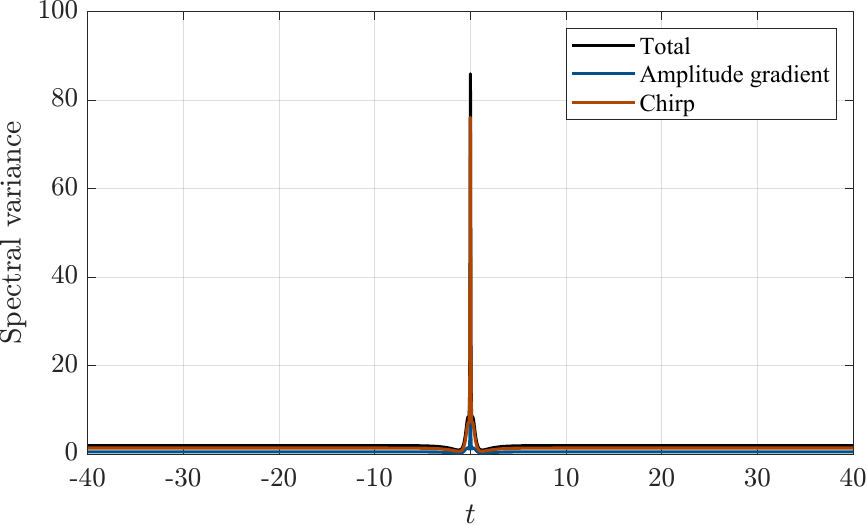}{a}{Configuration A}\hspace{4pt}%
		\KNpanel{.45}{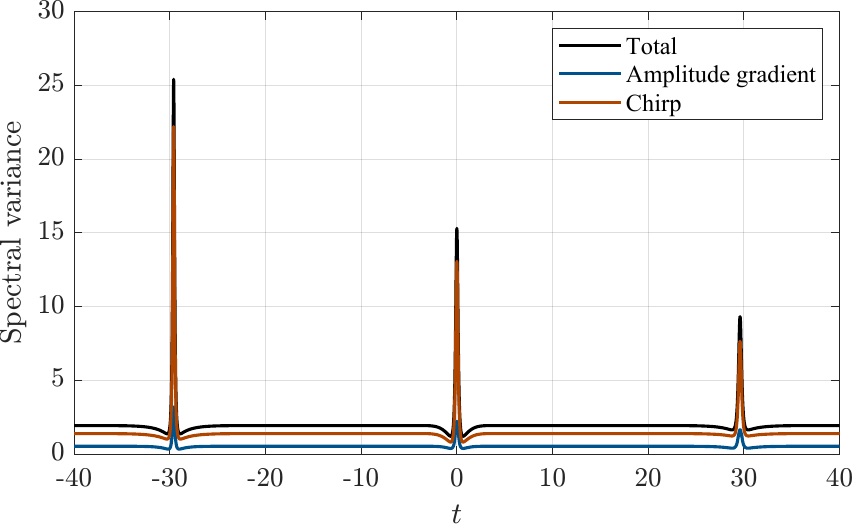}{b}{Configuration B}
		\caption{Spectral-variance decomposition $\sigma_k^2=V_A+V_C$ for spectrum I: amplitude-gradient contribution $V_A$ and chirp contribution $V_C$.}
		\label{fig:decomp}
	\end{figure*}

	Figure~\ref{fig:decomp} separates the spectral variance into
	the two contributions in Eq.~\eqref{eq:decomp}.
	At event $123$, the chirp term accounts for about $88.6\%$
	of the total variance. Between events $12$ and $123$, its
	share of the increase is
	\begin{equation}
		\frac{V_C^{(123)}-V_C^{(12)}}
		{(\sigma_k^{(123)})^2-(\sigma_k^{(12)})^2}
		\simeq0.891.
		\label{eq:iv_chirp_fraction}
	\end{equation}
	The superscripts here identify the event times at which the
	full-field quantities are evaluated. Thus the increase in
	intensity-weighted chirp variance accounts for most of the
	spectral broadening in this comparison, with a smaller
	amplitude-gradient contribution.
	
	The spectral skewness values at events $123$ and $12$ are $1.72818$ and $1.72460$, respectively, and differ only slightly despite the substantial difference in spectral width.
	
	\subsection{Equal-amplitude control}
	\label{sec:equal_amplitude_control}
	
	The events considered above have different heights. To compare collisions with equal peak amplitudes, we introduce spectrum II.
	\begin{equation}
		\begin{aligned}
			\lambda_1=\frac{1+\ii}{2},\quad
			\lambda_2=\frac{\sqrt2}{4}+\frac{\ii}{2},\quad
			\lambda_3=\frac{\sqrt6}{4}+\frac{\ii}{2}.
		\end{aligned}
		\label{eq:equal_amplitude_spectrum}
	\end{equation}
	All three amplitudes are $2$, whereas the velocities are
	$(0,1/2,-1/2)$. We construct configurations A and B by the
	same center and phase conditions as above, evaluated with
	these new eigenvalues. Within this spectrum, both configurations
	have mass
	\begin{equation}
		\mathcal M=8\left[
		\frac{\pi}{4}+\arctan\sqrt2+
		\arctan\sqrt{\frac23}\right].
		\label{eq:equal_amplitude_mass}
	\end{equation}
	
	For configuration A, $s_j=\alpha_j=0$ again gives
	$q_A(0,0)=-6$. For configuration B, the construction
	\eqref{eq:anchor}--\eqref{eq:branch_affine} now has $c_1=1/4$.
	The $m=1$ branch is specified exactly by
	\begin{equation}
		\begin{aligned}
			s_{1,B}&=4(2\pi-c_0),\\
			s_{2,B}&=\log|F_{21}|,\  s_{3,B}=\log|F_{31}|,\\
			\alpha_{1,B}&=\operatorname{Arg}\!\left(\ee^{\ii Q_{12}(s_{1,B})}\right),\\
			\alpha_{2,B}&=0,\ 
			\alpha_{3,B}=\operatorname{Arg}\!\left(\ee^{-\ii Q_{23}}\right),
		\end{aligned}
		\label{eq:equal_amplitude_parameters}
	\end{equation}
	where $c_0$, $F_{jk}$, and $Q_{ij}$ are evaluated for spectrum II.
	The corresponding event points are
	\begin{equation}
		\begin{aligned}
			P_{12}&\simeq(-32.75132,-58.37628),\\
			P_{23}&=(0,0),\\
			P_{13}&\simeq(-32.35498,59.94834).
		\end{aligned}
		\label{eq:iv_control_events}
	\end{equation}
	All three leading pairwise amplitudes are $4$, and the largest
	absolute amplitude deviation is $3.82129\times10^{-14}$.
	For comparison, the less separated $m=0$ branch gives
	$|q_N(P_{23})|\simeq3.92996371$.
	
	\begin{table}[t]
		\caption{Equal-height pairwise collisions for spectrum II.
			Each event has $|q(P_a)|\simeq4$.
			IPR and $\sigma_k$ use the full field, $\sigma_{k,0.35}^{(a)}$
			uses the common Gaussian window at $t_{\mathrm{loc}}=0$.}
		\label{tab:equal_amplitude_control}
		\centering
		\setlength{\tabcolsep}{3pt}
		\begin{tabular}{crrrrr}
			\toprule
			Event & FWHM & $C_1^{(a)}$ & IPR & $\sigma_k$ & $\sigma_{k,0.35}^{(a)}$\\
			\midrule
			12 & 0.38186 & 0.41118 & 0.25315 & 3.89715 & 4.58823\\
			23 & 0.37046 & 0.39971 & 0.25093 & 3.90669 & 4.67890\\
			13 & 0.36072 & 0.38807 & 0.24929 & 3.92041 & 4.75483\\
			\bottomrule
		\end{tabular}
	\end{table}
	
	Despite their equal heights, the events have different peak
	widths and local mass fractions (Table~\ref{tab:equal_amplitude_control}).
	From event $12$ to event $13$, the intensity FWHM decreases from $0.38186$ to $0.36072$, the local mass fraction decreases from $0.41118$ to $0.38807$, and the windowed spectral width increases from $4.58823$ to $4.75483$.
	
\begin{figure*}[tp]
		\centering
		\KNpanel{.35}{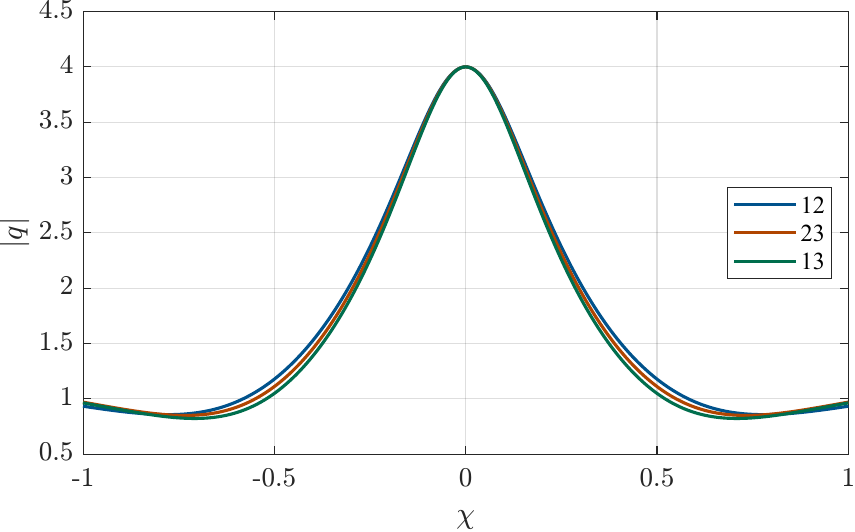}{a}{Amplitude}\hspace{2pt}%
		\KNpanel{.35}{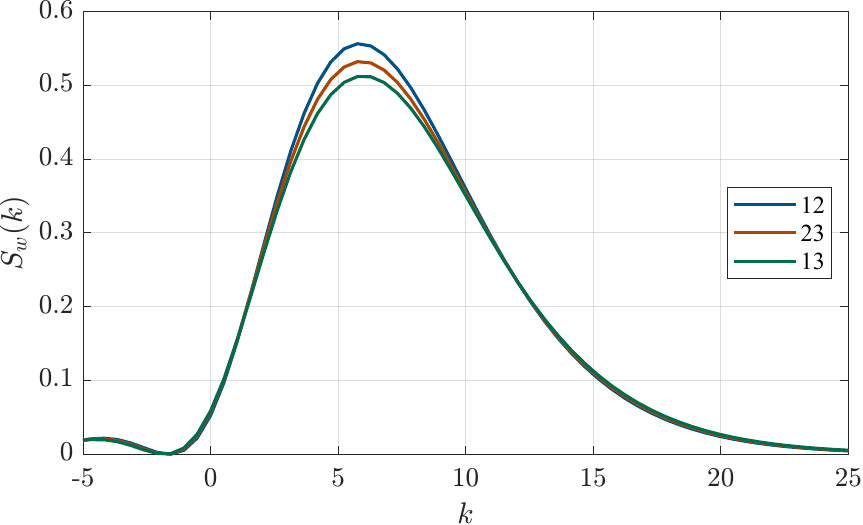}{b}{Windowed power spectrum}\par\vspace{2pt}
		\KNpanel{.35}{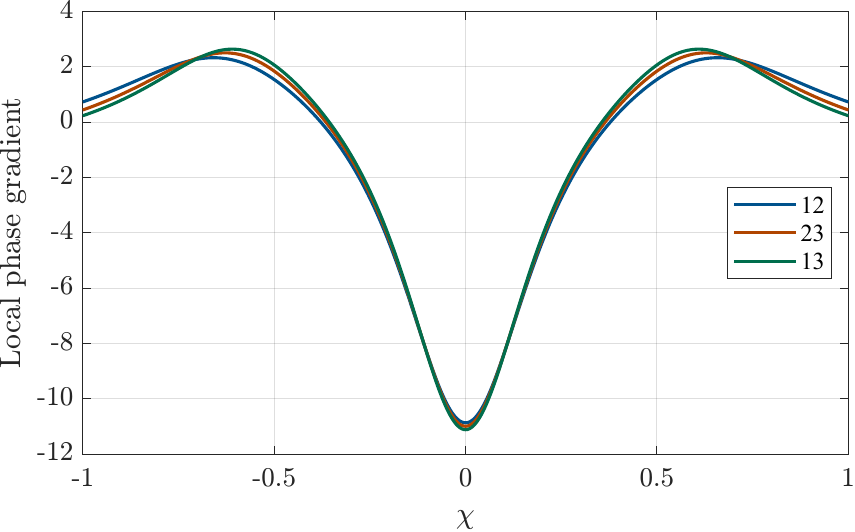}{c}{Chirp}\hspace{2pt}%
		\KNpanel{.35}{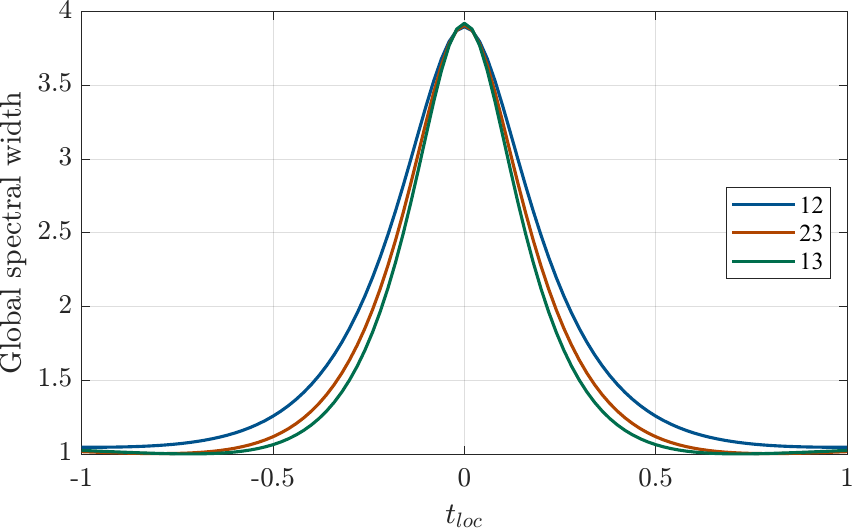}{d}{Full-field spectral width}
		\caption{Comparison of pairwise events for spectrum II.}
		\label{fig:equal_amplitude_control}
	\end{figure*}

	Figure~\ref{fig:equal_amplitude_control} also resolves differences
	in local chirp and power spectra. Equal single-soliton amplitudes
	fix the imaginary parts of the eigenvalues, but their different
	real parts still produce different velocities, widths, and phase
	structures. Equal collision heights therefore do not determine
	the surrounding waveform or its spectrum.
	
	\subsection{Position and phase detuning}
	\label{sec:detuning}
	
\begin{figure*}[tp]
		\centering
		\KNpanel{.4}{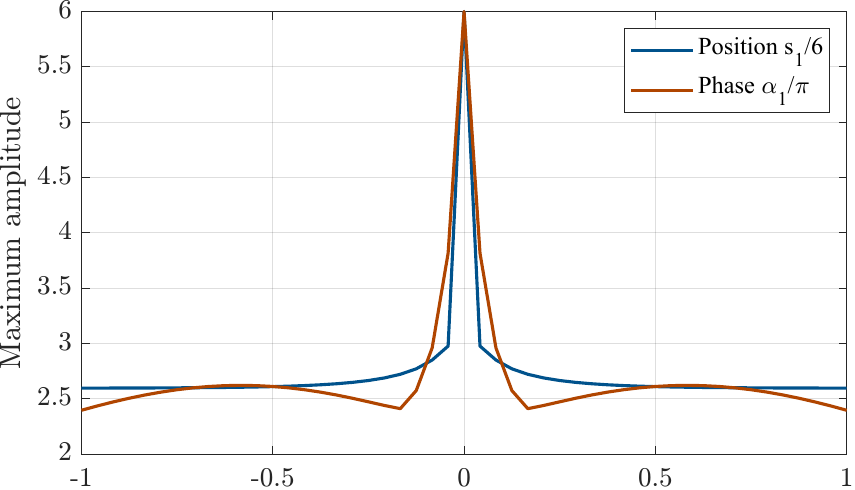}{a}{Maximum amplitude}\hspace{4pt}%
		\KNpanel{.4}{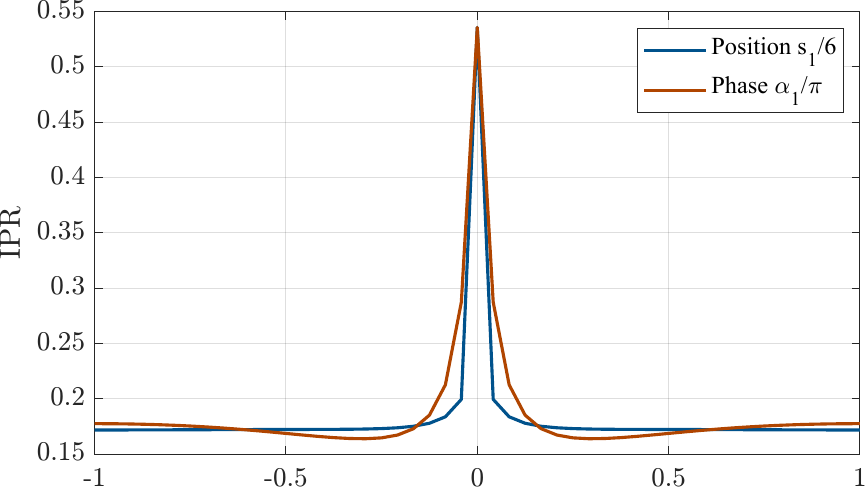}{b}{IPR}\par\vspace{2pt}
		\KNpanel{.4}{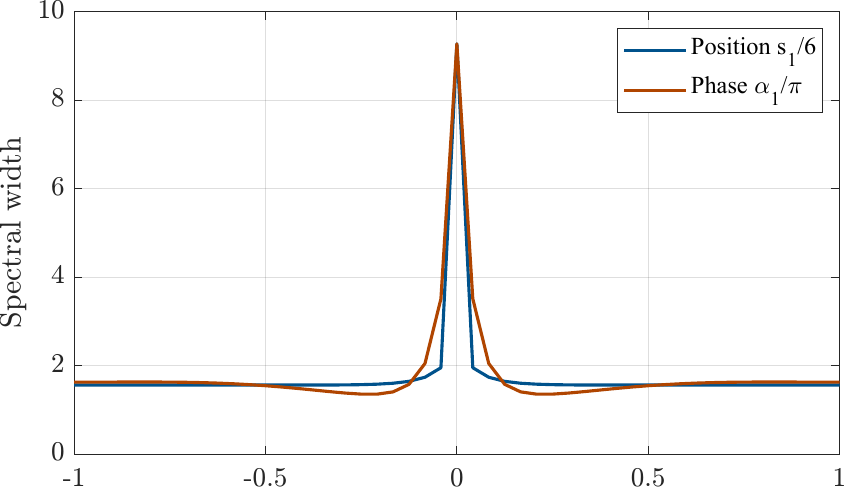}{c}{Spectral width}\hspace{4pt}%
		\KNpanel{.4}{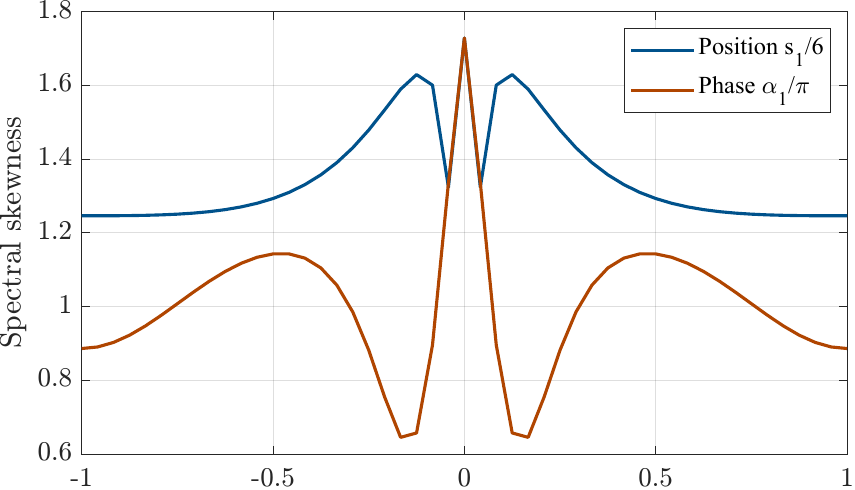}{d}{Spectral skewness}
		\caption{Response to separate variations of $s_1$ and $\alpha_1$ from configuration A, evaluated at $t=0$ for spectrum I. The horizontal coordinates are $s_1/6$ and $\alpha_1/\pi$, respectively.}
		\label{fig:detuning}
	\end{figure*}

	Starting from configuration A for spectrum I, we vary either
	$s_1$ or $\alpha_1$ while keeping the other parameters fixed.
	The scans use 49 equally spaced values on $s_1\in[-6,6]$
	and $\alpha_1\in[-\pi,\pi]$, respectively.
	Within these ranges, both scans give the largest
	$t=0$ spatial maximum at the synchronized parameters
	(Fig.~\ref{fig:detuning}).

	We also connect configurations A and B along
	\begin{equation}
		\begin{aligned}
			\boldsymbol s(h)&=h\boldsymbol s_B,\ 
			\boldsymbol\alpha(h)=h\boldsymbol\alpha_B,\ 
			h&=0,\frac18,\ldots,1.
		\end{aligned}
		\label{eq:iv_transition}
	\end{equation}
	The phase representatives are those fixed in Eq.~\eqref{eq:paramsB}, and the eigenvalues remain unchanged.
	
\begin{figure*}[tp]
		\centering
		\KNpanel{.4}{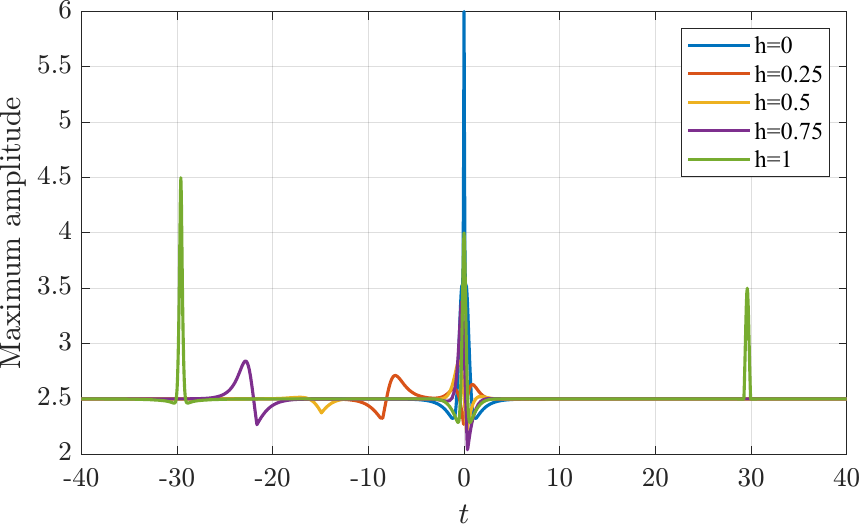}{a}{Maximum-amplitude time traces}\hspace{10pt}%
		\KNpanel{.4}{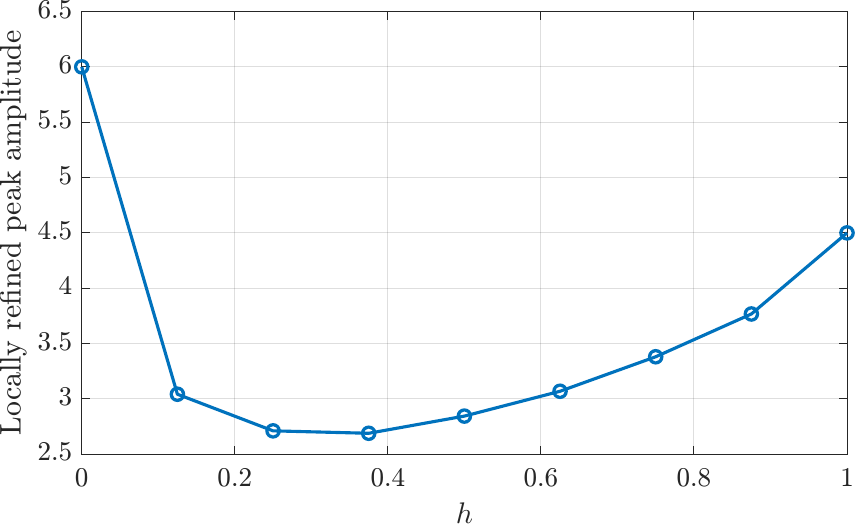}{b}{Refined peak amplitude}\par\vspace{2pt}
		\KNpanel{.4}{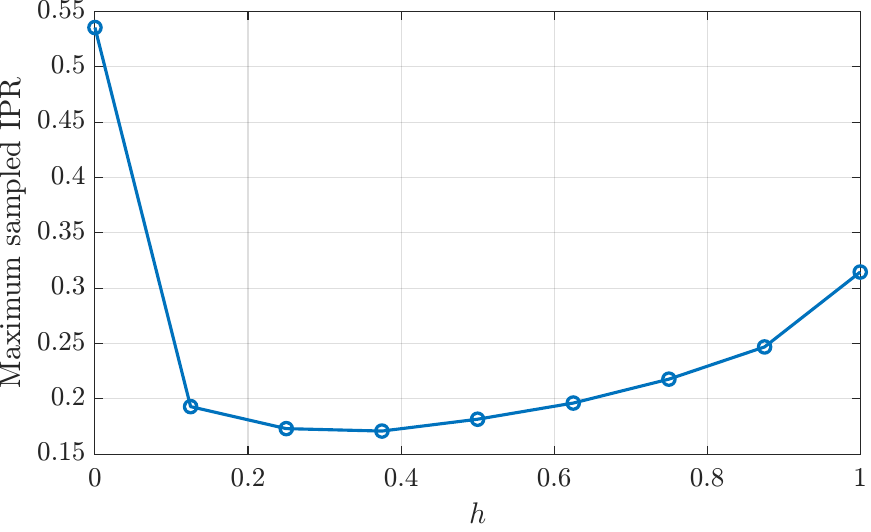}{c}{Maximum IPR}\hspace{10pt}%
		\KNpanel{.4}{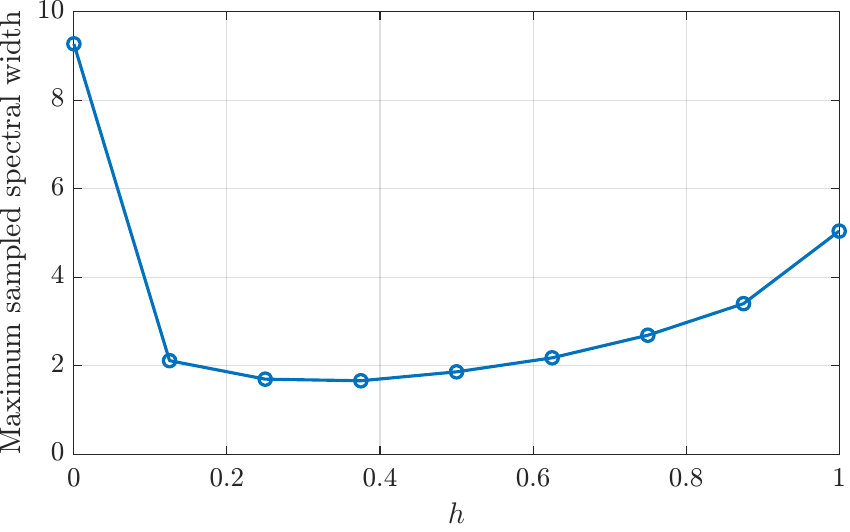}{d}{Maximum spectral width}
		\caption{Transition from configuration A to B for spectrum I.}
		\label{fig:transition}
	\end{figure*}

	In Fig.~\ref{fig:transition}, the locally refined space-time peak decreases from $6$ at $h=0$ to approximately $2.68949$ at $h=3/8$, then increases to $4.5$ at $h=1$. The sampled maximum spectral width follows the same decrease--increase trend. Intermediate points on this path generally do not satisfy the phase compatibility condition \eqref{eq:branch_cycle}. The variation therefore reflects changes in both collision geometry and relative phase.
	
\section{Local comparison with rational rogue waves}\label{sec:rw}
For spectrum I, we compare the local amplitude and phase profiles of the synchronized collision cores with those of exact DNLS rational rogue waves. We use a second-order rogue wave for the three-soliton collision $123$ and first-order rogue waves for the pairwise collisions $12$, $23$, and $13$.

The rational rogue-wave solutions are obtained by complex conjugation of the Darboux solutions in Ref.~\cite{Zhang2014} to match the convention in Eq.~\eqref{eq:kn}. In the original convention, $a$ and $c$ denote the background wavenumber and amplitude, respectively. Both parameters affect the shape of the rational profile. The complex profiles at synchronization are given in Appendix~\ref{app:rw}.

\subsection{Amplitude fitting and phase alignment}

For each event $e$ at $P_e=(x_e,t_e)$, we introduce local coordinates
\[
\chi=x-x_e,\qquad t_{\mathrm{loc}}=t-t_e,
\]
and write
$q(\chi,t_{\mathrm{loc}})=q_N(x_e+\chi,t_e+t_{\mathrm{loc}})$.
Let $Q_n$ denote the order-$n$ rational rogue-wave solution in our DNLS convention before phase alignment. With the event center fixed, we determine the shape parameters $a$ and $c$ by minimizing the amplitude difference at synchronization,
\[
\sum_{m=-400}^{400}
\left(|q(\chi_m,0)|-|Q_n(\chi_m,0;a,c)|\right)^2,
\]
where $\chi_m=0.0025m$ specifies the sampling points on $[-1,1]$. The fit is performed with $a,c>0$, and all fitted parameter pairs satisfy $2a>c^2$.

\begin{table}[t]
	\caption{Amplitude-fit parameters and relative amplitude $L^2$ errors for spectrum I at synchronization. The errors are normalized by the soliton-field norm on $[-1,1]$, without windowing.}
	\label{tab:fits}
	\centering
	\setlength{\tabcolsep}{3pt}
	\begin{tabular}{lrrrr}
		\toprule
		Event & Order & $a$ & $c$ & Relative error\\
		\midrule
		123 & 2 & 1.278092 & 1.209366 & 0.008081\\
		12 & 1 & 1.652390 & 1.575258 & 0.038776\\
		23 & 1 & 1.387238 & 1.380984 & 0.045231\\
		13 & 1 & 1.352791 & 1.170131 & 0.027420\\
		\bottomrule
	\end{tabular}
\end{table}

For each event, we align the phases at the collision center by setting $q_R=\ee^{\ii\delta_e}Q_n$, where
\[
\delta_e=\arg q(0,0)-\arg Q_n(0,0;a,c)
\pmod{2\pi}.
\]
The fitted parameters $a$, $c$, and the phase offset $\delta_e$ remain fixed throughout the subsequent comparisons. The numerical details and validation of the rational-wave solutions are given in Appendix~\ref{app:numerical_validation}.

Figure~\ref{fig:profiles} compares the amplitudes and local chirps at synchronization using the parameters in Table~\ref{tab:fits}. The chirp profiles characterize the agreement in spatial phase gradients, which do not enter the fitting objective.

\begin{figure*}[tp]
	\centering
	\KNpanel{.3}{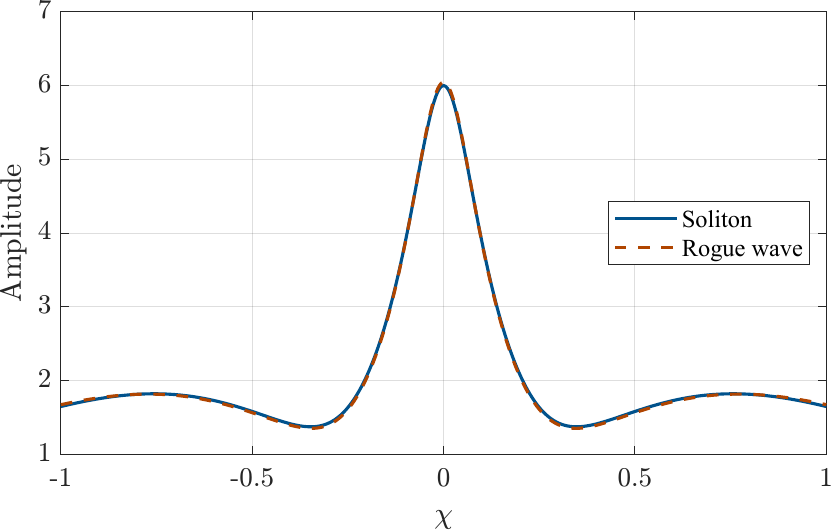}{a}{}\hspace{4pt}%
	\KNpanel{.3}{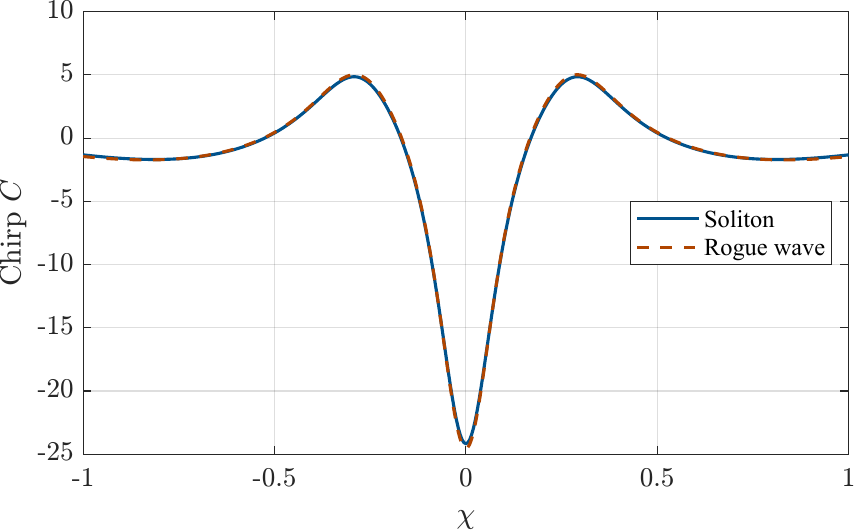}{b}{}\par\vspace{2pt}
	\KNpanel{.3}{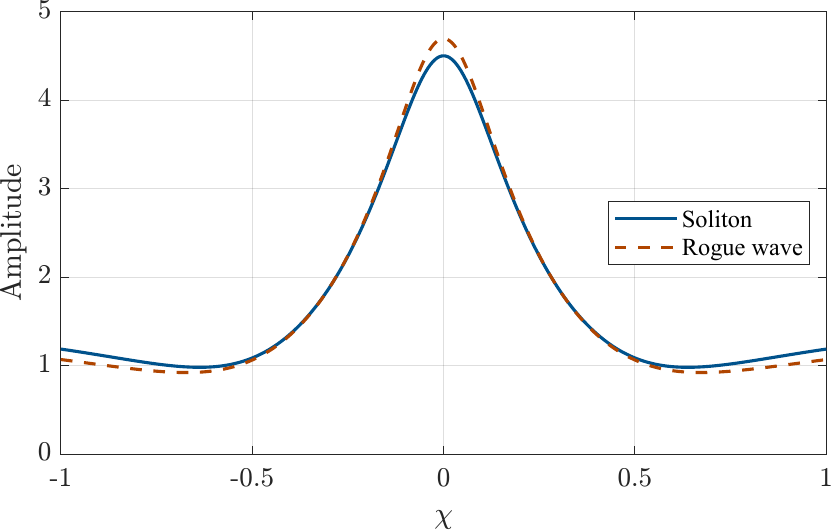}{c}{}\hspace{4pt}%
	\KNpanel{.3}{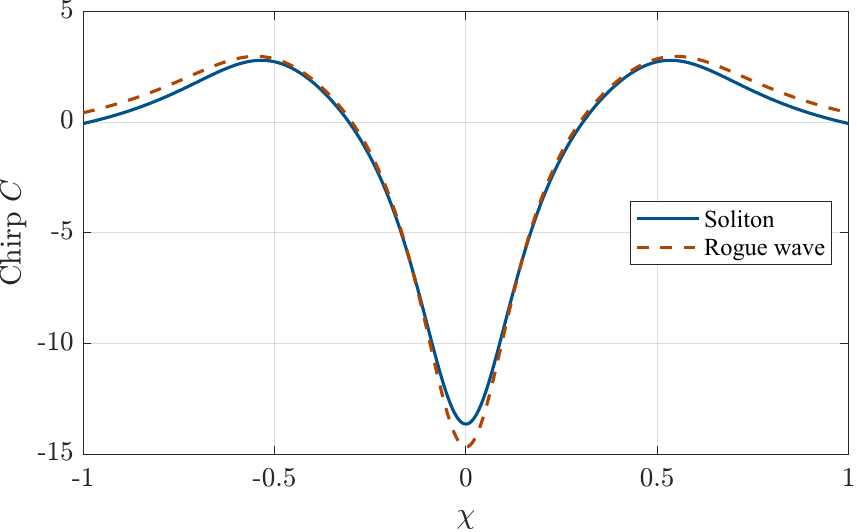}{d}{}\par\vspace{2pt}
	\KNpanel{.3}{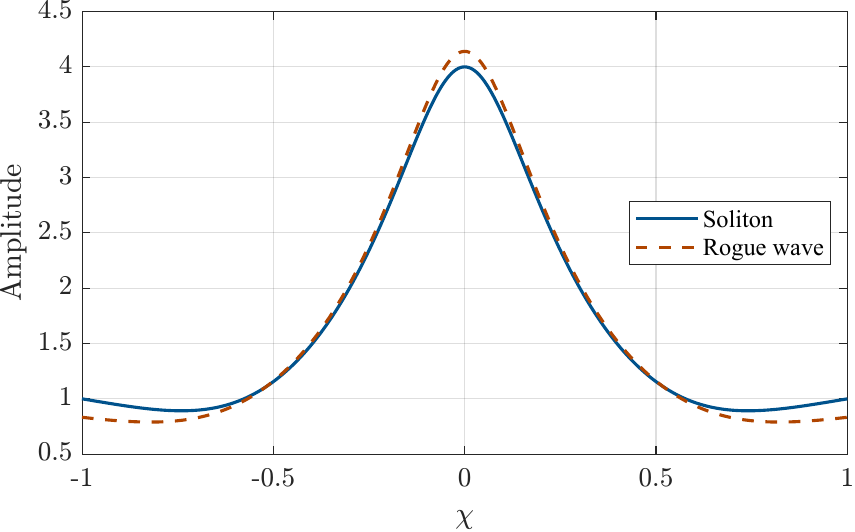}{e}{}\hspace{4pt}%
	\KNpanel{.3}{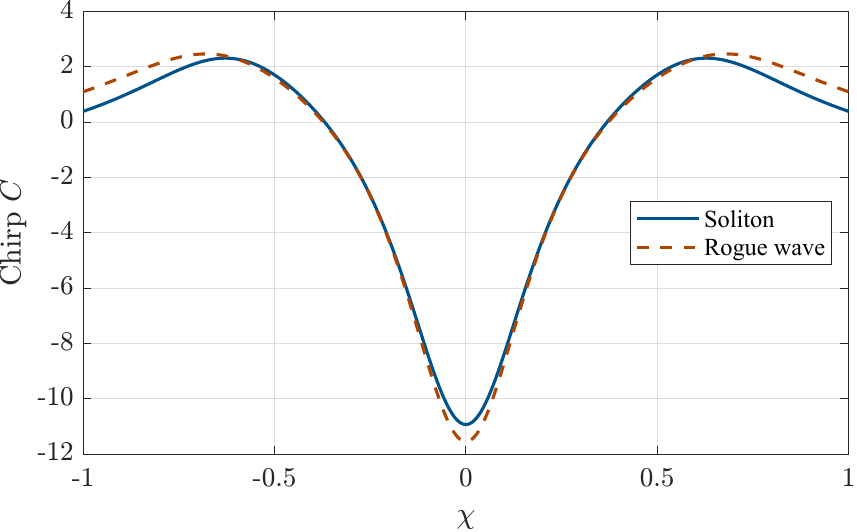}{f}{}\par\vspace{2pt}
	\KNpanel{.3}{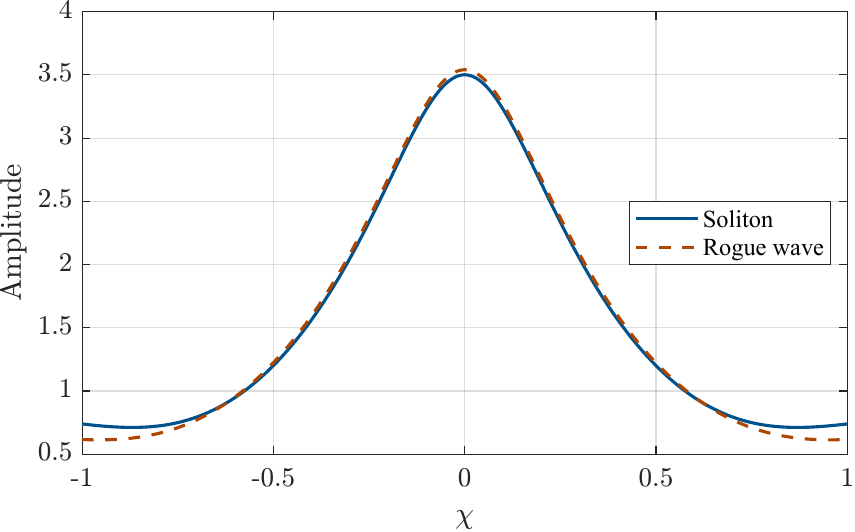}{g}{}\hspace{4pt}%
	\KNpanel{.3}{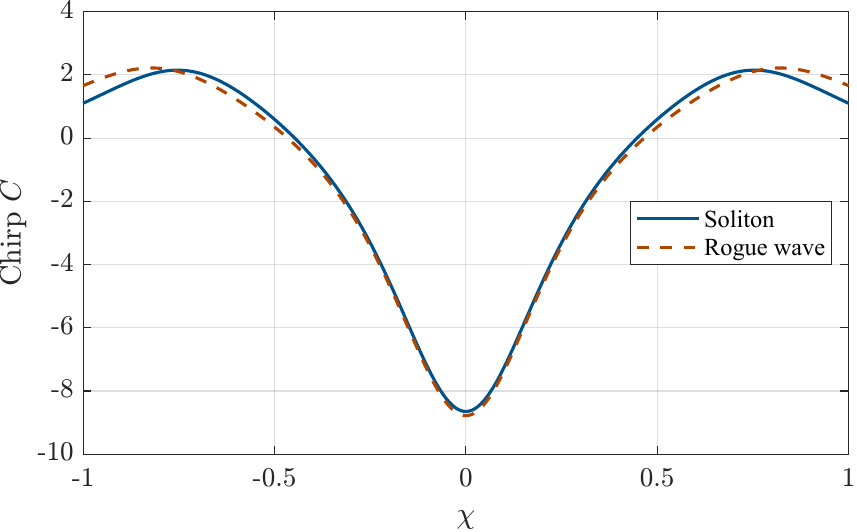}{h}{}
	\caption{Amplitudes and local chirps at synchronization for spectrum I. (a), (b) Event 123; (c), (d) Event 12; (e), (f) Event 23; (g), (h) Event 13.}
	\label{fig:profiles}
\end{figure*}

\subsection{Common-window error measures}

To compare the fields near the collision center, we introduce a common Gaussian window
\[
W_\sigma(\chi)=\exp[-\chi^2/(2\sigma^2)],
\qquad \sigma>0.
\]
Using discrete $L^2$ norms on the spatial and Fourier grids, we define the relative errors in amplitude, complex field, Fourier magnitude, and Fourier power spectrum as
\begin{equation}
	\begin{aligned}
		E_A&=\frac{\|W_\sigma(|q|-|q_R|)\|_2}
		{\|W_\sigma q\|_2},\ 
		E_q=\frac{\|W_\sigma(q-q_R)\|_2}
		{\|W_\sigma q\|_2},\\
		E_F&=\frac{\big\||\widehat{W_\sigma q}|-|\widehat{W_\sigma q_R}|\big\|_2}
		{\|\widehat{W_\sigma q}\|_2},\ 
		E_S=\frac{\big\||\widehat{W_\sigma q}|^2-|\widehat{W_\sigma q_R}|^2\big\|_2}
		{\big\||\widehat{W_\sigma q}|^2\big\|_2}.
	\end{aligned}
	\label{eq:fiterrors}
\end{equation}
Here the hat denotes the spatial Fourier transform. For the local chirps $C=\partial_\chi\arg q$ and $C_R=\partial_\chi\arg q_R$, we define the intensity-weighted relative error
\begin{equation}
	E_C=\left[
	\frac{\int_{\mathcal D}W_\sigma^2|q|^2(C-C_R)^2\,d\chi}
	{\int_{\mathcal D}W_\sigma^2|q|^2C^2\,d\chi}
	\right]^{1/2}.
	\label{eq:chirperror}
\end{equation}
The common domain $\mathcal D$ excludes points where either amplitude falls below $10^{-3}$ of its respective maximum on the local grid at that time.

By Parseval's identity, the relative complex-field error of the windowed fields is preserved under Fourier transformation. The reverse triangle inequality gives $E_A\le E_q$ and $E_F\le E_q$.

\begin{figure*}[tb]
	\centering
	\KNpanel{.48}{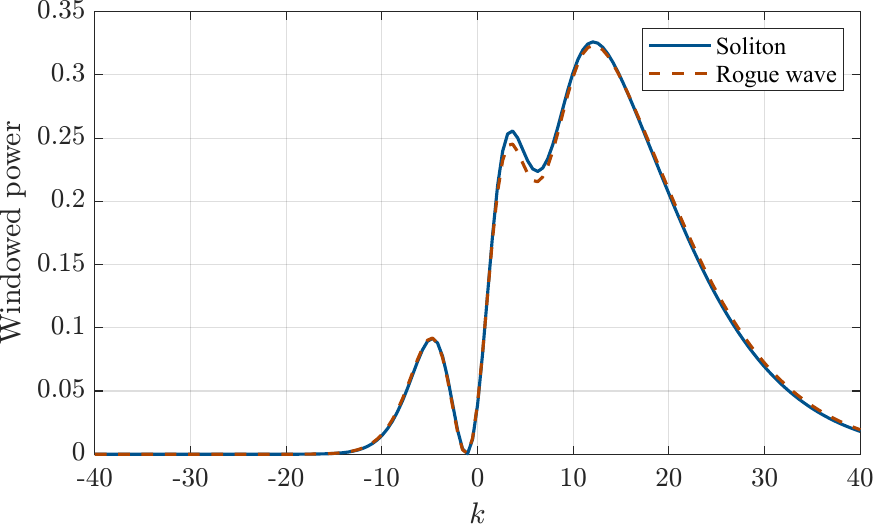}{a}{Event 123}\hspace{0pt}%
	\KNpanel{.48}{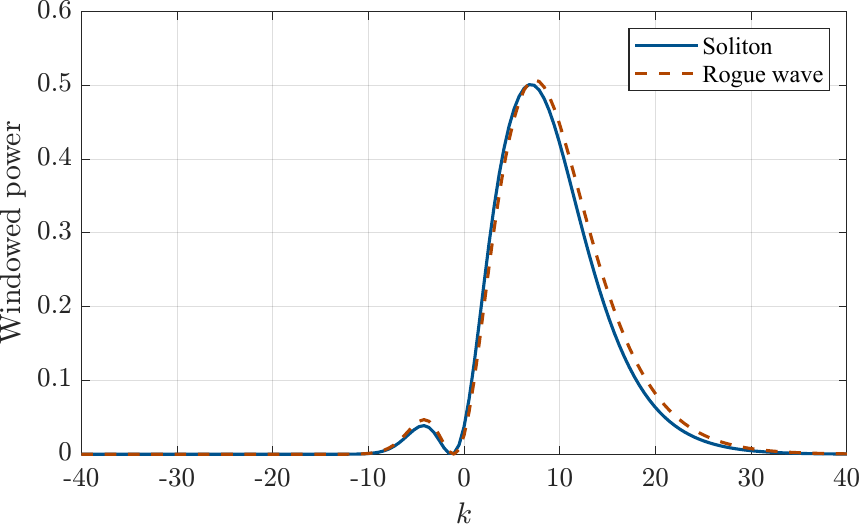}{b}{Event 12}\par\vspace{-2pt}
	\KNpanel{.48}{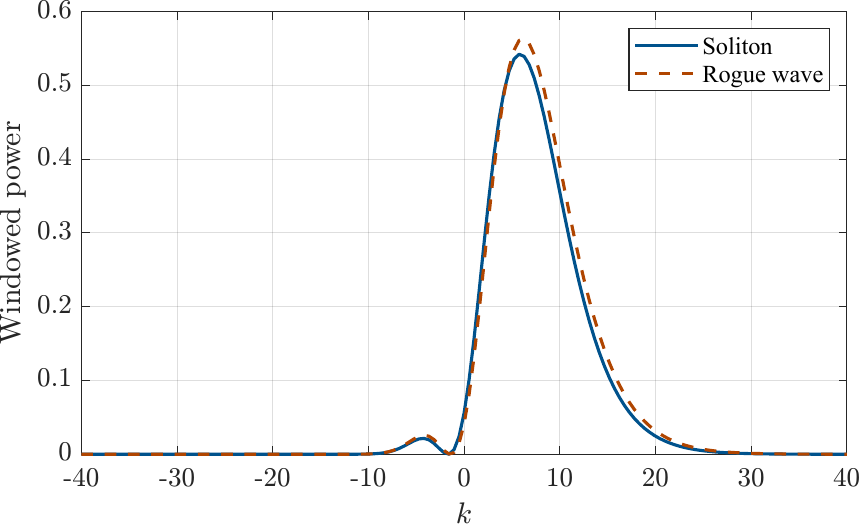}{c}{Event 23}\hspace{0pt}%
	\KNpanel{.48}{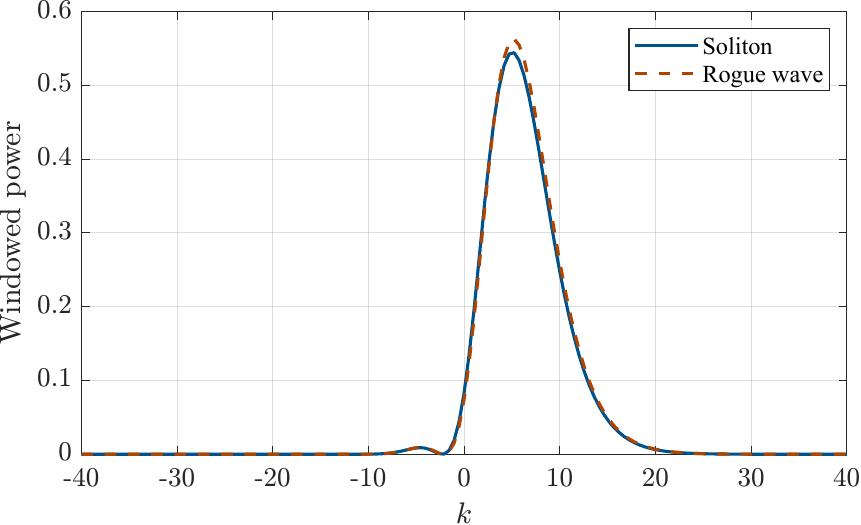}{d}{Event 13}
	\caption{Fourier power spectra of the windowed soliton fields and fitted rational waves at synchronization for spectrum I with $\sigma=0.35$. The spectral errors are evaluated over the full Fourier grid.}
	\label{fig:spectra}
\end{figure*}

The windowed power spectra in Fig.~\ref{fig:spectra} exhibit close agreement at synchronization. At $\sigma=0.35$, event $123$ has the smallest errors in all five measures (Table~\ref{tab:errors}). Its relative amplitude, complex-field, and chirp errors are $0.7\%$, $1.5\%$, and $1.3\%$, respectively. The agreement therefore extends beyond the fitted amplitude profiles to the local phase and spectral structures.

\begin{table}[t]
	\caption{Relative errors for spectrum I at $t_{\mathrm{loc}}=0$ with $\sigma=0.35$. All entries are percentages rounded to one decimal place.}
	\label{tab:errors}
	\centering
	\setlength{\tabcolsep}{4pt}
	\begin{tabular}{lrrrrr}
		\toprule
		Event & $E_A$ & $E_q$ & $E_F$ & $E_S$ & $E_C$\\
		\midrule
		123 & 0.7 & 1.5 & 1.5 & 2.2 & 1.3\\
		12 & 3.1 & 6.9 & 6.9 & 8.2 & 6.3\\
		23 & 2.9 & 5.9 & 5.9 & 7.9 & 4.9\\
		13 & 1.2 & 2.3 & 2.3 & 3.8 & 1.7\\
		\bottomrule
	\end{tabular}
\end{table}

\subsection{Time and window dependence}

\begin{figure*}[tp]
	\centering
	\KNpanel{.40}{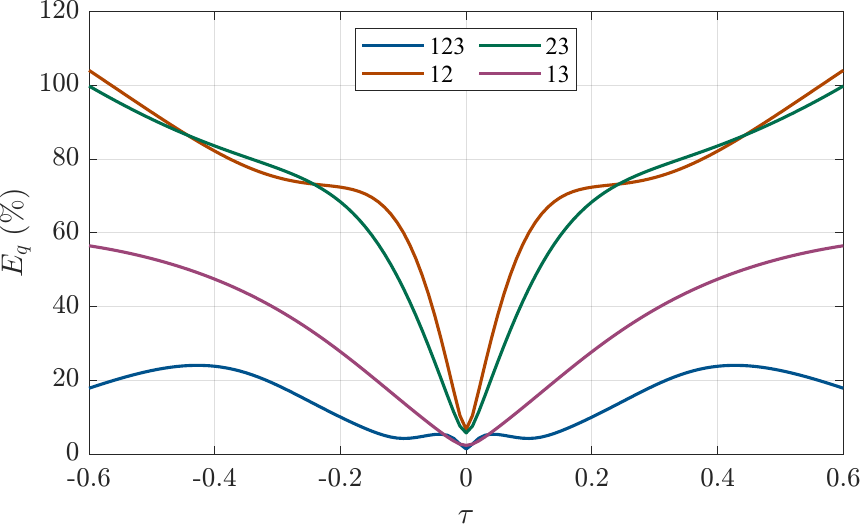}{a}{Complex-field error}\hspace{4pt}%
	\KNpanel{.40}{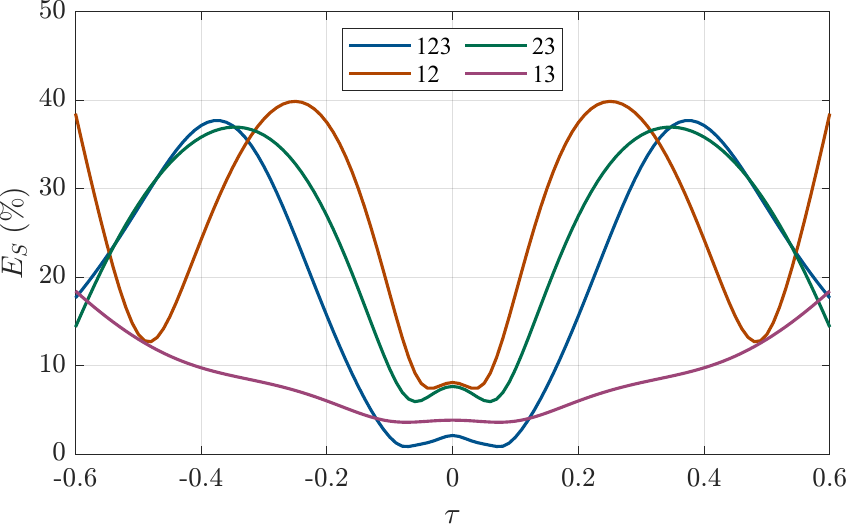}{b}{Power-spectrum error}\par\vspace{2pt}
	\KNpanel{.40}{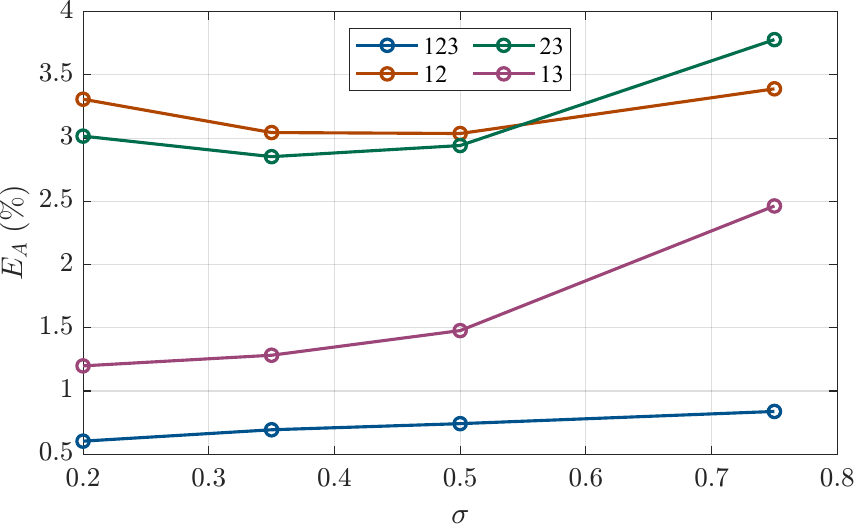}{c}{Amplitude error}\hspace{4pt}%
	\KNpanel{.40}{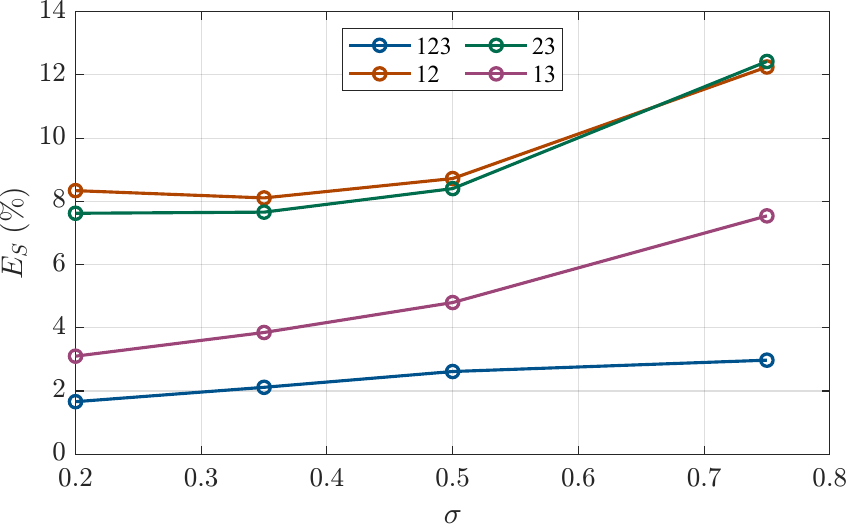}{d}{Power-spectrum error}
	\caption{Errors for fixed rational-wave parameters and phase alignment. (a), (b) $E_q$ and $E_S$ versus $\tau$ at $\sigma=0.35$. (c), (d) $E_A$ and $E_S$ versus $\sigma$ at synchronization.}
	\label{fig:errors}
\end{figure*}

Figure~\ref{fig:errors} shows the time dependence of $E_q$ and $E_S$ at $\sigma=0.35$ and the window dependence of $E_A$ and $E_S$ at synchronization.

At $\sigma=0.35$ and $t_{\mathrm{loc}}=0.6$, the Fourier-magnitude errors $E_F$ are approximately $12.7\%$, $23.7\%$, $11.8\%$, and $13.6\%$ for events $123$, $12$, $23$, and $13$, respectively. The corresponding complex-field errors $E_q$ are $18.5\%$, $105.3\%$, $101.6\%$, and $55.0\%$. In particular, events $12$ and $23$ exhibit substantial complex-field discrepancies despite their much smaller Fourier-magnitude errors. A spatially uniform phase difference can increase $E_q$ without affecting $E_F$. Agreement in Fourier magnitude alone therefore does not establish agreement in the complex-field evolution.

The spatial extent of the approximation is limited by the different boundary conditions of the two fields. The multi-soliton field decays to zero as $|\chi|\to\infty$, whereas the rational wave approaches a plane wave of amplitude $c$. A wider window therefore includes a greater contribution from the regions away from the collision core, where the two fields differ.

\section{Discussion and Conclusions}
	We have investigated transient focusing and spectral broadening in synchronized soliton collisions governed by the DNLS equation with zero boundary conditions. Our results show that spatial phase variations can contribute more to spectral broadening than amplitude variations and that a broader Fourier spectrum need not imply stronger spatial concentration.
	
	By varying the norming constants at fixed discrete eigenvalues, we constructed distinct synchronized collision configurations. For multi-soliton solutions with simple discrete eigenvalues and distinct soliton velocities, single-point synchronization is achieved by aligning the centers and phases of all asymptotic
	middle states at a common space-time point. Exact reconstruction at this point yields a complex field value whose modulus equals the sum of the individual asymptotic soliton amplitudes. For multi-point synchronization, the local conditions must account for spectator-induced position and phase shifts. These conditions are compatible if and only if different collision events assign the same global norming constant to each shared soliton. When the spectator solitons are distributed as assumed and are sufficiently far from the corresponding collision regions, the error in the amplitude-sum relation is exponentially small in the separation scale.
	
	The collision amplitude alone does not determine the spatial concentration or spectral structure of the focusing wave field. For both discrete spectra examined, single-point synchronization of all three solitons produces stronger spatial concentration and a broader Fourier spectrum than the separated pairwise collisions at their respective synchronization times. The DNLS conservation laws yield an exact proportionality between changes in the IPR and shifts of the spectral centroid along a given solution. In the unequal-amplitude example considered here, the spectral width at single-point synchronization of all three solitons is approximately $1.84$ times that at the highest-amplitude pairwise collision. The increase in the chirp contribution accounts for approximately $89\%$ of the difference in spectral variance between these two events. Envelope compression alone therefore cannot explain the observed spectral broadening. In the equal-amplitude example considered here, the three synchronized pairwise collisions in the same multi-soliton solution reach nearly identical peak amplitudes yet differ in spatial concentration and spectral width. Among these events, broader spectra correspond to lower IPR values, indicating weaker spatial concentration of the full field. Thus, the positive proportionality between changes in the IPR and changes in spectral variance for the focusing NLS equation does not generally extend to the DNLS equation. A broader Fourier spectrum therefore need not imply stronger spatial concentration of wave intensity.
	
	The cores of synchronized three-soliton and pairwise collisions examined here resemble second- and first-order DNLS rational rogue waves, respectively. Although the shape parameters of the rational waves are determined solely by fitting the amplitude profiles at synchronization, close agreement is also observed in the local complex field and Fourier magnitude after phase alignment at the collision center. The approximation is necessarily local in space because the multi-soliton field decays to zero, whereas the rational rogue wave approaches a nonzero plane-wave background. With the fitted parameters and phase alignment held fixed, the complex-field errors for some events increase appreciably away from the synchronization time, even though the Fourier magnitudes remain relatively close. 
	
    An explicit analytical link between the amplitude and phase profiles near synchronization points and the discrete eigenvalues and compatible norming constants remains to be established. Such an analysis could help determine the parameters of the approximating rational rogue waves directly from these scattering data and establish the conditions for the validity of the approximation and its range in space and time.
	
\begin{acknowledgments}
	We are grateful to each member of our discussion group for their suggestions. This work was supported by the National Natural Science Foundation of China under Grant No. 12575005 and the Shanxi Province Science Foundation under Grant No. 202303021221031.
\end{acknowledgments}  

\appendix
\section{Linear reconstruction and the interpolation proof}
\label{app:syncproof}

\subsection{From the determinant formula to the linear system}
\label{app:linear_reconstruction}

Since $\widetilde\Omega=EK$ and $\Omega=\bar E K^{\mathsf T}$,
the coupled equations in Eq.~\eqref{eq:linear} give
$Ag=\bm\eta$ and $f=\Omega g$. For invertible $A$, substitution
of $g=A^{-1}\bm\eta$ into the matrix determinant lemma gives
\begin{equation}
	\begin{aligned}
		\frac{\det(A+\bm\eta Y_0\Omega)}{\det A}
		&=
		1+Y_0\Omega A^{-1}\bm\eta
		=1+Y_0f=\omega,\\
		\frac{\det(A+\bm\eta\one^{\mathsf T})}{\det A}-1
		&=
		\one^{\mathsf T}A^{-1}\bm\eta
		=\one^{\mathsf T}g=G.
	\end{aligned}
	\label{eq:app_determinant_reduction}
\end{equation}
Substitution into Eq.~\eqref{eq:det} yields
$q_N=4\ii\omega^{-2}G$ whenever $\omega\ne0$.
Invertibility of $A$ and nonvanishing of $\omega$
for synchronized data are proved below.

\subsection{Construction of the interpolation polynomial}
\label{app:sync_construction}

Consider a nonempty spectral set $\mathcal U$,
with $n=|\mathcal U|$, and synchronized data
\[
\eta_j=B_j^{(\mathcal U)}w,
\quad |w|=1,\quad j\in\mathcal U.
\]
All matrices, vectors, and sums in this subsection
are restricted to $\mathcal U$.

Define $ D_{\mathcal U}(\zeta) =\prod_{k\in\mathcal U}(\zeta^2-\lambda_k^2),\  \widetilde D_{\mathcal U}(\zeta)=\prod_{k\in\mathcal U}(\zeta^2-\bar\lambda_k^{\,2}),\
\Lambda_{\mathcal U}=\prod_{k\in\mathcal U}
\frac{\lambda_k}{\bar\lambda_k}.$ The spectral normalization in Eq.~\eqref{eq:B}
can be written as
\begin{equation}
	B_j^{(\mathcal U)}	=
	\Lambda_{\mathcal U}^{2}
	\frac{\widetilde D_{\mathcal U}(\lambda_j)}
	{D_{\mathcal U}'(\lambda_j)}.
	\label{eq:interpolation_B}
\end{equation}
Taking the complex conjugate of
Eq.~\eqref{eq:interpolation_B} gives
\begin{equation}
	\bar B_j^{(\mathcal U)}
	=
	\Lambda_{\mathcal U}^{-2}
	\frac{D_{\mathcal U}(\bar\lambda_j)}
	{\widetilde D_{\mathcal U}'(\bar\lambda_j)},
	\label{eq:app_conjugate_B}
\end{equation}
where $|\Lambda_{\mathcal U}|=1$ has been used.

The residues of $\mathcal A$ and $\mathcal B$ in
Eq.~\eqref{eq:auxiliary_rational} are $f_j$ at $\bar\lambda_j$
and $g_j$ at $\lambda_j$, respectively.
The coupled equations therefore give
\begin{equation}
	\begin{aligned}
		\operatorname*{Res}_{\zeta=\lambda_j}
		\mathcal B(\zeta)=
		\eta_j\mathcal A(\lambda_j),\ 
		\operatorname*{Res}_{\zeta=\bar\lambda_j}
		\mathcal A(\zeta)=
		-\bar\eta_j\mathcal B(\bar\lambda_j).
	\end{aligned}
	\label{eq:app_residue_relations}
\end{equation}

Multiplication by the pole denominators produces
two polynomials:
$\widetilde D_{\mathcal U}\mathcal A$ is even and
monic of degree $2n$, while
$D_{\mathcal U}\mathcal B$ is odd of degree at most
$2n-1$.
To combine their residue conditions, set
\begin{equation}
	p_{\mathcal U}(\zeta)
	=
	\widetilde D_{\mathcal U}(\zeta)\mathcal A(\zeta)
	-
	\frac{D_{\mathcal U}(\zeta)\mathcal B(\zeta)}
	{w\Lambda_{\mathcal U}^{2}}.
	\label{eq:app_polynomial_construction}
\end{equation}
At $\lambda_j$, using $g_j=\eta_j\mathcal A(\lambda_j)$ gives
\begin{equation}
	\begin{aligned}
		p_{\mathcal U}(\lambda_j)
		&=
		\left[
		\widetilde D_{\mathcal U}(\lambda_j)
		-
		\frac{D_{\mathcal U}'(\lambda_j)\eta_j}
		{w\Lambda_{\mathcal U}^{2}}
		\right]\mathcal A(\lambda_j)=0.
	\end{aligned}
	\label{eq:app_first_zero}
\end{equation}

Since $\mathcal A$ and the denominators are even,
whereas $\mathcal B$ is odd, the second residue
relation yields
\begin{equation}
	\begin{aligned}
		p_{\mathcal U}(-\bar\lambda_j)=
		\left[
		-\widetilde D_{\mathcal U}'(\bar\lambda_j)\bar\eta_j
		+
		\frac{D_{\mathcal U}(\bar\lambda_j)}
		{w\Lambda_{\mathcal U}^{2}}
		\right]\mathcal B(\bar\lambda_j)=0.
	\end{aligned}
	\label{eq:app_second_zero}
\end{equation}
Here we used Eq.~\eqref{eq:app_conjugate_B} and
$\bar w=w^{-1}$.

Thus the construction in Eqs.~\eqref{eq:sync_polynomial} and
\eqref{eq:sync_interpolation} applies with $\mathcal S$ replaced by
$\mathcal U$ and $p$ by $p_{\mathcal U}$.

These expressions also establish existence.
They have the required parity and poles, with
$\mathcal A=1+\OO(\zeta^{-2})$ and
$\mathcal B=\OO(\zeta^{-1})$ at infinity.
Their residues satisfy
\begin{equation}
	\begin{aligned}
		\operatorname*{Res}_{\zeta=\lambda_j}\mathcal B(\zeta)
		&=
		\frac{w\Lambda_{\mathcal U}^{2}
			p_{\mathcal U}(-\lambda_j)}
		{2D_{\mathcal U}'(\lambda_j)}
		=
		\eta_j\mathcal A(\lambda_j),\\
		\operatorname*{Res}_{\zeta=\bar\lambda_j}\mathcal A(\zeta)
		&=
		\frac{p_{\mathcal U}(\bar\lambda_j)}
		{2\widetilde D_{\mathcal U}'(\bar\lambda_j)}
		=
		-\bar\eta_j\mathcal B(\bar\lambda_j).
	\end{aligned}
	\label{eq:app_residue_verification}
\end{equation}
Parity determines the residues at the negative poles.
The resulting partial-fraction expansions therefore
have the form \eqref{eq:auxiliary_rational} and solve
the full linear system on $\mathcal U$.

\subsection{Uniqueness and regularity of the reconstruction}
\label{app:sync_uniqueness}

Consider a solution of the homogeneous linear system,
and form the associated functions
$\mathcal A_{\mathrm h}$ and $\mathcal B_{\mathrm h}$.
The constant term $1$ is absent from
$\mathcal A_{\mathrm h}$, so
\[
\mathcal A_{\mathrm h}=\OO(\zeta^{-2}),
\quad
\mathcal B_{\mathrm h}=\OO(\zeta^{-1}).
\]
Consequently,
\begin{equation}
	p_{\mathrm h}(\zeta)
	=
	\widetilde D_{\mathcal U}(\zeta)
	\mathcal A_{\mathrm h}(\zeta)
	-
	\frac{D_{\mathcal U}(\zeta)
		\mathcal B_{\mathrm h}(\zeta)}
	{w\Lambda_{\mathcal U}^{2}}
	\label{eq:interpolation_homogeneous}
\end{equation}
is a polynomial of degree at most $2n-1$.
The same calculation as in
Eqs.~\eqref{eq:app_first_zero} and
\eqref{eq:app_second_zero} gives
\[
p_{\mathrm h}(\lambda_j)=p_{\mathrm h}(-\bar\lambda_j)=0,
\quad j\in\mathcal U.
\]
It follows that $p_{\mathrm h}\equiv0$.
Its even and odd parts vanish separately, implying
$\mathcal A_{\mathrm h}=\mathcal B_{\mathrm h}=0$.
All their residues therefore vanish, so the
homogeneous vectors satisfy $f=g=0$.

The homogeneous coupled system is equivalent to
$Ag=0$ with $f=\Omega g$.
Thus $A$ has a trivial kernel and is invertible.
This proves uniqueness of the constructed solution.

The endpoint evaluation in Eq.~\eqref{eq:sync_reconstruction_values},
with $\mathcal S$ replaced by $\mathcal U$, gives
$\omega=\Lambda_{\mathcal U}\ne0$. Thus the reconstruction is regular.

\section{Spectator reduction and its error estimate}
\label{app:reduction}

We derive the effective norming data and the finite-separation
estimate used in Theorem~\ref{thm:local_value}.

\subsection{Elimination and effective norming data}

\begin{lemma}[Regular spectator reduction]
	\label{lem:spectator_reduction}
	Fix the spectrum, a partition
	$\mathcal S=\mathcal U\cup J^-\cup J^+$, and nonzero active residues
	$\eta_j$, $j\in\mathcal U$, at an observation point. Define
	$\eta_j^{\mathrm{red}}=\eta_j\prod_{\ell\in J^+}F_{j\ell}^{-2}$.
	Suppose that the active reconstruction from these effective residues
	has invertible matrix $A^{\mathrm{red}}$ and nonzero factor
	$\omega^{\mathrm{red}}$. As
	\begin{equation}
		\begin{aligned}
			\varepsilon_{\mathrm{sp}}
			&:=\max\!\bigl(\{0\}\cup\{|\eta_\ell|:\ell\in J^-\}
			\\ &\quad{}\cup\{|\eta_\ell|^{-1}:\ell\in J^+\}\bigr)
			\to0,
			\label{eq:reduction_small_parameter}
		\end{aligned}
	\end{equation}
	the full reconstruction is well defined for sufficiently small
	$\varepsilon_{\mathrm{sp}}$, and
	\begin{equation}
		q_N=q_{\mathcal U}^{\mathrm{red}}
		+\OO(\varepsilon_{\mathrm{sp}}).
		\label{eq:regular_reduction}
	\end{equation}
	The estimate is uniform on compact sets of active residues for
	which these two regularity conditions hold, and is independent of
	the spectator phases.
\end{lemma}

\begin{proof}
	Write Eq.~\eqref{eq:linear} as
	\begin{equation}
		\begin{aligned}
			H\boldsymbol y&=\boldsymbol d,\quad
			H=\begin{pmatrix} I&-EK\\-\bar E K^{\mathsf T}&I\end{pmatrix},\\
			\boldsymbol y&=\begin{pmatrix}g\\f\end{pmatrix},\quad
			\boldsymbol d=\begin{pmatrix}\bm\eta\\0\end{pmatrix}.
		\end{aligned}
		\label{eq:reduction_block_system}
	\end{equation}
	Here each identity block has size $N$, and $\det H=\det A$.
	Divide the first-block row for each $\ell\in J^+$ by $\eta_\ell$
	and its second-block row by $\bar\eta_\ell$. Denote the resulting
	system by $\widehat H\boldsymbol y=\widehat{\boldsymbol d}$. Its formal limit
	$H_0\boldsymbol y_0=\boldsymbol d_0$ is obtained by setting
	$\eta_\ell=\bar\eta_\ell=0$ on $J^-$ and
	$\eta_\ell^{-1}=\bar\eta_\ell^{-1}=0$ on $J^+$.
	
	In this limiting system, $g_{J^-}=f_{J^-}=0$, whereas the
	large-exponent rows impose
	\begin{equation}
		1+\sum_mK_{\ell m}f_m=0,\quad
		\sum_mK_{m\ell}g_m=0,\quad \ell\in J^+.
		\label{eq:reduction_constraints}
	\end{equation}
	Subscripts on vectors and matrices denote restriction to the
	indicated index sets. Let $\mathcal C=K_{J^+J^+}$. This Cauchy matrix is invertible because the
	spectral points $\lambda_j^2$ are distinct and lie in the upper
	half-plane. Solving the constraints gives
	\begin{equation}
		f_{J^+}=-\mathcal C^{-1}
		(\one_{J^+}+K_{J^+\mathcal U}f_{\mathcal U}),\quad
		g_{J^+}=-\mathcal C^{-\mathsf T}
		K_{\mathcal UJ^+}^{\mathsf T}g_{\mathcal U}.
		\label{eq:reduction_spectator_residues}
	\end{equation}
	When $J^+$ is empty, the terms involving $\mathcal C$ are absent.
	
	The active equations become
	\begin{equation}
		\begin{aligned}
			g_{\mathcal U}&=E_{\mathcal U}\boldsymbol u
			+E_{\mathcal U}\widehat K f_{\mathcal U},\ 
			f_{\mathcal U}=\bar E_{\mathcal U}\widehat K^{\mathsf T}g_{\mathcal U},\\
			\widehat K&=K_{\mathcal U\mathcal U}
			-K_{\mathcal UJ^+}\mathcal C^{-1}K_{J^+\mathcal U},\ 
			\boldsymbol u=\one_{\mathcal U}-K_{\mathcal UJ^+}\mathcal C^{-1}\one_{J^+}.
		\end{aligned}
		\label{eq:reduction_active_system}
	\end{equation}
	For a single eliminated index $\ell$, direct substitution gives
	\begin{equation}
		K_{jm}-\frac{K_{j\ell}K_{\ell m}}{K_{\ell\ell}}
		=K_{jm}\frac{\lambda_j^2-\lambda_\ell^2}{\lambda_j^2-\bar \lambda_\ell^2}
		\frac{\bar \lambda_m^2-\bar \lambda_\ell^2}{\bar \lambda_m^2-\lambda_\ell^2}.
		\label{eq:reduction_kernel_identity}
	\end{equation}
	Repeated elimination therefore yields
	\begin{equation}
		\widehat K_{jm}=h(\lambda_j^2)K_{jm}\overline{h(\lambda_m^2)},\quad
		u_j=h(\lambda_j^2),\quad j,m\in\mathcal U,
		\label{eq:reduction_schur_factors}
	\end{equation}
	where
	\begin{equation}
		\begin{gathered}
			h(z)=\prod_{\ell\in J^+}
			\frac{z-\lambda_\ell^2}{z-\bar\lambda_\ell^2},\ 
			h_j=h(\lambda_j^2),\  h_0=h(0),\  |h_0|=1.
		\end{gathered}
		\label{eq:local_h}
	\end{equation}
	To verify the second
	identity, consider $1-K_{\lambda^2,J^+}\mathcal C^{-1}\one_{J^+}$, where
	$(K_{\lambda^2,J^+})_\ell=2\bar\lambda_\ell/(\lambda^2-\bar \lambda_\ell^2)$.
	This rational function tends to one at infinity, has possible poles
	only at $\bar \lambda_\ell^2$, and vanishes at every $\lambda_\ell^2$,
	$\ell\in J^+$. Its numerator after multiplication by
	$\prod_{\ell\in J^+}(\lambda^2-\bar \lambda_\ell^2)$ is consequently the monic
	polynomial $\prod_{\ell\in J^+}(\lambda^2-\lambda_\ell^2)$.
	
	Make the invertible change of active variables
	\begin{equation}
		g_j^*=h_jg_j,\quad f_j^*=\bar h_jf_j,\quad
		\eta_j^*=\eta_jh_j^2.
		\label{eq:reduction_starred_residues}
	\end{equation}
	Eqs.~\eqref{eq:reduction_active_system} then reduce to
	\begin{equation}
		g_j^*=\eta_j^*\left(1+\sum_{m\in\mathcal U}K_{jm}f_m^*\right),
		\quad f_j^*=\bar\eta_j^*\sum_{m\in\mathcal U}K_{mj}g_m^*.
		\label{eq:reduction_starred_system}
	\end{equation}
	These are the usual residue equations for the active spectral set.
	
	To recover the physical field, form $\mathcal A_0,\mathcal B_0$
	from the full limiting residues as in Eq.~\eqref{eq:auxiliary_rational}.
	The constraints give $\mathcal A_0(\lambda_\ell)=0$ and
	$\mathcal B_0(\bar\lambda_\ell)=0$ for $\ell\in J^+$.
	Parity and cancellation of these zeros and the spectator poles show
	that
	\begin{equation}
		\mathcal A^*(\zeta)=\frac{\mathcal A_0(\zeta)}{h(\zeta^2)},\quad
		\mathcal B^*(\zeta)=h(\zeta^2)\mathcal B_0(\zeta)
		\label{eq:reduction_rational_factors}
	\end{equation}
	have only active poles. Their residues are precisely $f_j^*,g_j^*$:
	$h(\bar \lambda_j^2)^{-1}=\bar h_j$ and $h(\lambda_j^2)=h_j$.
	At zero and infinity this gives
	\begin{equation}
		\omega_0=h_0\omega^*,\quad G_0=G^*,\quad
		q_0=h_0^{-2}q^*.
		\label{eq:reduction_gauge}
	\end{equation}
	Under a common multiplier $\gamma$, $|\gamma|=1$, the residue
	equations are covariant under
	$(\eta,g,f)\mapsto(\gamma\eta,\gamma g,f)$, thus $q$ is multiplied
	by $\gamma$ and $\omega$ is unchanged. Taking $\gamma=h_0^{-2}$
	gives the effective residues
	\begin{equation}
		\eta_j^{\mathrm{red}}
		=h_0^{-2}\eta_jh_j^2
		=\eta_j\prod_{\ell\in J^+}F_{j\ell}^{-2}.
		\label{eq:local_phase_reduction}
	\end{equation}
	Consequently, $q_0=q_{\mathcal U}^{\mathrm{red}}$.
	Using Eq.~\eqref{eq:B} also gives
	\begin{equation}
		\frac{r_j^{\mathrm{red}}}{B_j^{(\mathcal U)}}
		=\ee^{s_j+\ii\alpha_j}
		\prod_{\ell\in J^-}F_{j\ell}
		\prod_{\ell\in J^+}F_{j\ell}^{-1},
		\label{eq:reduction_effective_coordinates}
	\end{equation}
	which proves the center--phase formulas in
	Eq.~\eqref{eq:local_coordinate_interface}. 
	The invertibility of the effective active system, the invertible
	changes of active variables, and the invertibility of $\mathcal C$
	prove that $H_0$ is nonsingular. Also
	$\omega_0=h_0\omega^{\mathrm{red}}\ne0$.
	The normalized finite system satisfies
	\[
	\widehat H-H_0=\OO(\varepsilon_{\mathrm{sp}}),\quad
	\widehat{\boldsymbol d}-\boldsymbol d_0
	=\OO(\varepsilon_{\mathrm{sp}}).
	\]
	The inverse-matrix perturbation identity gives
	$\boldsymbol y-\boldsymbol y_0=\OO(\varepsilon_{\mathrm{sp}})$, and continuity of
	$4\ii\omega^{-2}G$ near $\omega_0\ne0$ proves
	Eq.~\eqref{eq:regular_reduction}. On a compact regular set of
	active data the inverse norm is bounded and $|\omega_0|$ is bounded
	away from zero, proving uniformity. The perturbation estimates use
	only spectator moduli, so spectator phases do not affect the bound.
\end{proof}

\subsection{Explicit finite-separation bounds}
\label{app:localerror}

We now give constants for the one-event estimate in
Theorem~\ref{thm:local_value}.
All vector norms are Euclidean and matrix norms are the induced
operator norms. The case $J=\varnothing$ is exact, so assume
$J\ne\varnothing$ and put $\varepsilon=\ee^{-\Delta}$. Use the normalized
system and its limit from Eq.~\eqref{eq:reduction_block_system}.

The definition of $\Delta$ gives
\begin{equation}
	\begin{aligned}
		|\eta_\ell|
		&=|B_\ell^{(\mathcal S)}|\ee^{\xi_\ell^0}
		\le |B_\ell^{(\mathcal S)}|\varepsilon,
		&&\ell\in J^-,\\
		|\eta_\ell|^{-1}
		&=|B_\ell^{(\mathcal S)}|^{-1}\ee^{-\xi_\ell^0}
		\le |B_\ell^{(\mathcal S)}|^{-1}\varepsilon,
		&&\ell\in J^+.
	\end{aligned}
	\label{eq:local_residue_scales}
\end{equation}
Eq.~\eqref{eq:local_residue_scales} and the
Frobenius norm bound therefore give
\begin{equation}
	\|\widehat H-H_0\|\le C_H\varepsilon,\quad
	\|\widehat{\boldsymbol d}-\boldsymbol d_0\|\le C_d\varepsilon,
	\label{eq:local_system_error}
\end{equation}
where
\begin{align}
	C_H^2
	&=\sum_{\ell\in J^-}|B_\ell^{(\mathcal S)}|^2
	\sum_{m=1}^N\bigl(|K_{\ell m}|^2+|K_{m\ell}|^2\bigr)\nonumber\\ &\quad{}+2\sum_{\ell\in J^+}|B_\ell^{(\mathcal S)}|^{-2},\nonumber\\
	C_d^2&=\sum_{\ell\in J^-}|B_\ell^{(\mathcal S)}|^2.
	\label{eq:local_entry_constants}
\end{align}
The limiting active system is synchronized. Its regularity follows
from Theorem~\ref{thm:complete_value}, and the elimination in
Appendix~\ref{app:reduction} then proves that $H_0$ is invertible.
Set
\begin{equation}
	\begin{gathered}
		M_0=\|H_0^{-1}\|,\quad  \boldsymbol y_0=H_0^{-1}\boldsymbol d_0,\\ C_{\mathrm{res}}=2M_0(C_d+C_H\|\boldsymbol y_0\|).
		\label{eq:local_residue_constant}
	\end{gathered}
\end{equation}
If $M_0C_H\varepsilon\le1/2$, the Neumann-series bound gives
$\|\widehat H^{-1}\|\le2M_0$. Subtraction of the finite and
limiting systems yields
\begin{equation}
	\widehat H(\boldsymbol y-\boldsymbol y_0)
	=(\widehat{\boldsymbol d}-\boldsymbol d_0)
	-(\widehat H-H_0)\boldsymbol y_0,
	\quad \|\boldsymbol y-\boldsymbol y_0\|\le C_{\mathrm{res}}\varepsilon.
	\label{eq:local_residue_error}
\end{equation}
Since the row scaling is invertible, $H$ and hence $A$ are
invertible under the same condition.

The two quantities entering the physical reconstruction satisfy
\begin{equation}
	|\omega-\omega_0|\le\|Y_0\|C_{\mathrm{res}}\varepsilon,\quad
	|G-G_0|\le\sqrt N C_{\mathrm{res}}\varepsilon.
	\label{eq:local_reconstruction_errors}
\end{equation}
Eq.~\eqref{eq:reduction_gauge} and the synchronized active
values give
\begin{equation}
	\omega_0=h_0\Lambda_{\mathcal U},\quad
	G_0=\ii\ee^{\ii\phi_*}h_0^2\Lambda_{\mathcal U}^2
	\sum_{j\in\mathcal U}\nu_j.
	\label{eq:local_limiting_scalars}
\end{equation}
Thus $|\omega_0|=1$ and $|G_0|=\sum_{j\in\mathcal U}\nu_j$.
If $\|Y_0\|C_{\mathrm{res}}\varepsilon\le1/2$, then
$1/2\le|\omega|\le3/2$, and
$|\omega^{-2}-\omega_0^{-2}|
\le10\|Y_0\|C_{\mathrm{res}}\varepsilon$.
Using $q_0=q_{\mathcal U}^{\mathrm{red}}$, we obtain
\begin{align}
	|q_N-q_{\mathcal U}^{\mathrm{red}}|
	&\le4|\omega|^{-2}|G-G_0|
	+4|\omega^{-2}-\omega_0^{-2}|\,|G_0|\nonumber\\
	&\le C_{\mathcal U}\varepsilon,
	\label{eq:local_explicit_field_bound}
\end{align}
with the admissible choices
\begin{align}
	C_{\mathcal U}
	&=C_{\mathrm{res}}\left(16\sqrt N
	+40\|Y_0\|\sum_{j\in\mathcal U}\nu_j\right),\nonumber\\
	\Delta_0
	&=\log\max\{1,\,2M_0C_H,\,2\|Y_0\|C_{\mathrm{res}}\}.
	\label{eq:local_explicit_constants}
\end{align}
It remains to verify that these constants have only the stated
dependence. At synchronization,
\begin{equation}
	\eta_j(P)=\ee^{\ii\phi_*}\eta_j^{\mathrm{can}},\quad
	\eta_j^{\mathrm{can}}
	=B_j^{(\mathcal U)}\prod_{\ell\in J^+}F_{j\ell}^2,
	\quad j\in\mathcal U.
	\label{eq:local_fixed_active_data}
\end{equation}
The event coordinates have therefore disappeared from the limiting
system. To remove the common phase, put $\gamma=\ee^{\ii\phi_*}$
and $T_\gamma=\diag(\gamma I,I)$ on the unknown vector $(g,f)$.
Let $L_\gamma$ be diagonal on the equation rows, with multiplier
$\gamma$ on the first-block rows outside $J^+$ and on the
second-block rows in $J^+$, and multiplier one on all other rows.
Both matrices are unitary, and direct inspection of the normalized
limiting equations gives
\begin{equation}
	\begin{aligned}
		H_0(\phi_*)&=L_\gamma H_0(0)T_\gamma^{-1},\\
		\boldsymbol d_0(\phi_*)&=L_\gamma\boldsymbol d_0(0),\quad
		\boldsymbol y_0(\phi_*)=T_\gamma\boldsymbol y_0(0).
	\end{aligned}
	\label{eq:local_phase_uniformity}
\end{equation}
Consequently, $M_0$ and $\|\boldsymbol y_0\|$ are independent of $\phi_*$ and
can be evaluated at phase zero. Together with
Eq.~\eqref{eq:local_entry_constants}, this proves that
$C_{\mathcal U}$ and $\Delta_0$ depend only on the fixed spectrum,
the active set, and the spectator sectors. No spectator phase or
actual separation enters these constants.
Evaluating the same formulas for each
$(\mathcal U_a,J_a^\pm)$ gives the constants
$C_a,\Delta_{0,a}$ in Theorem~\ref{thm:local_value}.

\section{Three-soliton branches and separation}
\label{app:compatibility_construction}

We derive the general branch slope and the admissibility checks
for the three-soliton construction in
Section~\ref{sec:comparison_construction}.

\subsection{Affine intersections and the phase branches}

For three solitons, write $v_f>v_g>v_h$.
Place the $fh$ event at $(x_0,t_0)$ and introduce
\begin{equation}
	\begin{aligned}
		X&=x-x_0,\quad T=t-t_0,\\
		\widehat s_j&=s_j+\kappa_j(x_0-v_jt_0),\\
		\widehat\alpha_j&=\alpha_j-\Psi_j(x_0,t_0).
	\end{aligned}
	\label{eq:anchored_parameters}
\end{equation}
Then $\xi_j^0=\widehat s_j+\kappa_j(X-v_jT)$.
The sign $\tau=1$ specifies the order $fg,fh,gh$,
and $\tau=-1$ specifies the reverse order.
Choose the spectator signs as
\[
\operatorname{sgn}\xi_g^0(P_{fh})=\tau,\quad
\operatorname{sgn}\xi_h^0(P_{fg})
=\operatorname{sgn}\xi_f^0(P_{gh})=-\tau.
\]
Equation~\eqref{eq:local_coordinate_alignment} at the origin gives
\[
\widehat s_f=\tau\rho_{fg},\quad
\widehat s_h=\tau\rho_{hg},\quad
\widehat s_g=y.
\]
The effective center-line intercepts at the remaining events are
\begin{equation}
	\begin{aligned}
		b_f^{(fg)}&=-\frac{\tau(\rho_{fg}+\rho_{fh})}{\kappa_f},\
		b_g^{(fg)}=-\frac{y+\tau\rho_{gh}}{\kappa_g},\\
		b_g^{(gh)}&=-\frac{y+\tau\rho_{gf}}{\kappa_g},\
		b_h^{(gh)}=-\frac{\tau(\rho_{hg}+\rho_{hf})}{\kappa_h}.
	\end{aligned}
	\label{eq:line_intercepts}
\end{equation}
Solving the two intersections gives
\begin{equation}
	\begin{aligned}
		T_{fg}&=\frac{b_g^{(fg)}-b_f^{(fg)}}{v_f-v_g},&
		X_{fg}&=b_f^{(fg)}+v_fT_{fg},\\
		T_{gh}&=\frac{b_h^{(gh)}-b_g^{(gh)}}{v_g-v_h},&
		X_{gh}&=b_h^{(gh)}+v_hT_{gh}.
	\end{aligned}
	\label{eq:eventaffine}
\end{equation}

Subtracting the effective phase conditions at each event yields
\begin{equation}
	\begin{aligned}
		Q_{fg}&=\Psi_f(X_{fg},T_{fg})-\Psi_g(X_{fg},T_{fg})-\tau(\varphi_{fh}-\varphi_{gh}),\\
		Q_{fh}&=\tau(\varphi_{fg}-\varphi_{hg}),\\
		Q_{gh}&=\Psi_g(X_{gh},T_{gh})-\Psi_h(X_{gh},T_{gh})-\tau(\varphi_{gf}-\varphi_{hf}).
	\end{aligned}
	\label{eq:threeQ}
\end{equation}
These quantities prescribe
$\widehat\alpha_f-\widehat\alpha_g$,
$\widehat\alpha_f-\widehat\alpha_h$, and
$\widehat\alpha_g-\widehat\alpha_h$, respectively, modulo $2\pi$.
Their compatibility condition is
$Q_{fg}-Q_{fh}+Q_{gh}=2\pi m$.
For the construction in Section~\ref{sec:comparison_construction},
$(f,g,h)=(2,1,3)$, $\tau=1$, and $(x_0,t_0)=(0,0)$.
Thus $Q_{fg}=-Q_{12}$, $Q_{fh}=Q_{23}$, and $Q_{gh}=Q_{13}$,
which recovers Eq.~\eqref{eq:branch_cycle}.

The event coordinates are affine in $y$ and the carrier phase
is linear in $X,T$. Hence
$Q_{fg}-Q_{fh}+Q_{gh}=c_0+c_1y$, with
$c_0=[Q_{fg}-Q_{fh}+Q_{gh}]_{y=0}$.
Differentiating Eq.~\eqref{eq:eventaffine} gives
\[
\begin{aligned}
	T'_{fg}&=-\frac{1}{\kappa_g(v_f-v_g)},&
	X'_{fg}&=v_fT'_{fg},\\
	T'_{gh}&=\frac{1}{\kappa_g(v_g-v_h)},&
	X'_{gh}&=v_hT'_{gh}.
\end{aligned}
\]
Substitution into Eq.~\eqref{eq:iv_carrier} then gives
\begin{equation}
	\begin{aligned}
		c_1=\frac{1}{\kappa_g}\bigg[
		&\frac{v_f-v_h}{4}
		+\frac{\kappa_f^2-\kappa_g^2}{v_f-v_g}+\frac{\kappa_h^2-\kappa_g^2}{v_g-v_h}\bigg].
	\end{aligned}
	\label{eq:slope}
\end{equation}
For $c_1\ne0$, the compatible values are
$y_m=(2\pi m-c_0)/c_1$, as in Eq.~\eqref{eq:branch}.
If $c_1=0$, compatibility requires $c_0\in2\pi\mathbb Z$,
when this holds, the phase condition places no restriction on $y$.

\subsection{Temporal order and reference-coordinate separation}

For a candidate pair event $ij$ with spectator $k$, its reference
exponent coordinate is
\[
\xi_k^0(P_{ij})=\widehat s_k
+\kappa_k(X_{ij}-v_kT_{ij}).
\]
Write $\sigma=\tau$ at $fg$ and $gh$, and $\sigma=-\tau$ at $fh$.
The strict sector and separation check, in the coordinates of
Theorem~\ref{thm:local_value}, is
\begin{equation}
	D_{\mathrm{ref}}^{(ij)}:=-\sigma\xi_k^0(P_{ij})
	\ge L_{\mathrm{sep}}>0,
	\quad ij\in\{fg,fh,gh\}.
	\label{eq:screen_raw}
\end{equation}
This both realizes the assumed sector and gives
$D_{\mathrm{ref}}^{(ij)}=|\xi_k^0(P_{ij})|$. Since the anchored event
has $T_{fh}=0$, the temporal order is equivalent to
\begin{equation}
	\tau T_{fg}<0,\quad \tau T_{gh}>0.
	\label{eq:screen_order}
\end{equation}

All five conditions give lower bounds on the same signed parameter
$w=\tau y$. To see their direction, define the positive coefficients
\[
\begin{aligned}
	a_t&=\frac1{\kappa_g(v_f-v_g)},&
	b_t&=\frac1{\kappa_g(v_g-v_h)},\\
	K_h&=\frac{\kappa_h(v_f-v_h)}{\kappa_g(v_f-v_g)},&
	K_f&=\frac{\kappa_f(v_f-v_h)}{\kappa_g(v_g-v_h)}.
\end{aligned}
\]
Let $T_{fg}^0=T_{fg}(0)$, $T_{gh}^0=T_{gh}(0)$, and let $u_h,u_f$
be the values of $\xi_h^0(P_{fg})$, $\xi_f^0(P_{gh})$ at $y=0$.
Eq.~\eqref{eq:eventaffine} gives
\[
\begin{aligned}
	&T_{fg}=T_{fg}^0-a_ty,\ T_{gh}=T_{gh}^0+b_ty,\\
	&\xi_h^0(P_{fg})=u_h-K_hy,\  \xi_f^0(P_{gh})=u_f-K_fy,\\ &\xi_g^0(P_{fh})=y.
\end{aligned}
\]
Consequently, Eqs.~\eqref{eq:screen_raw}--\eqref{eq:screen_order} become
\[
\begin{aligned}
	w&>\max\left\{\frac{\tau T_{fg}^0}{a_t},
	-\frac{\tau T_{gh}^0}{b_t}\right\},\\
	w&\ge\max\left\{\frac{L_{\mathrm{sep}}+\tau u_h}{K_h},
	L_{\mathrm{sep}},
	\frac{L_{\mathrm{sep}}+\tau u_f}{K_f}\right\}.
\end{aligned}
\]
The admissible $y$ therefore form a half-line, whose endpoint may be
open or closed according to which bound is active. When $c_1\ne0$,
substitution of $w_m=\tau(2\pi m-c_0)/c_1$ selects an integer tail
in the direction determined by $\operatorname{sgn}(\tau/c_1)$.
For every finite $L_{\mathrm{sep}}$, this tail contains infinitely
many branches. When $c_1=0$ and phase closure holds, these inequalities
restrict the continuous family to the same half-line.

The shifted spectator coordinate used to describe the isolated
spectator geometry is
\begin{equation}
	\xi_k^{(ij)}=\xi_k^0(P_{ij})-\sigma R_k,\quad
	R_k=\rho_{ki}+\rho_{kj}.
	\label{eq:screen_corrected_coordinate}
\end{equation}
Here $R_k>0$, since $\lambda_j^2$ lie in the upper half-plane and
$|\lambda_j^2-\bar \lambda_k^2|>|\lambda_j^2-\lambda_k^2|$ for distinct indices. Its signed separation
is related to the reference separation by
\[
D_{\mathrm{shift}}^{(ij)}:=-\sigma\xi_k^{(ij)}
=D_{\mathrm{ref}}^{(ij)}+R_k.
\]
Thus a threshold on the shifted coordinate is converted to the
strict reference check by
$D_{\mathrm{shift}}^{(ij)}\ge L_{\mathrm{sep}}+R_k$.
The separation in Theorem~\ref{thm:local_value} is
$D_{\mathrm{ref}}^{(ij)}$, not $D_{\mathrm{shift}}^{(ij)}$.

\section{Conserved quantity and Fourier centroid}
\label{app:diagnosticidentities}

For the smooth decaying fields considered here, write
$\rho=|q|^2$ and $\mathcal J=\operatorname{Im}(\bar q q_x)$.
Eq.~\eqref{eq:kn}, written as
$q_t=\ii q_{xx}-(\rho q)_x$, implies
\begin{align}
	\rho_t
	&=2\operatorname{Re}(\bar q q_t)
	=-2\operatorname{Im}(\bar q q_{xx})
	-2\operatorname{Re}\bigl[\bar q(\rho q)_x\bigr]\nonumber\\
	&=-2\mathcal J_x-3\rho\rho_x .
	\label{eq:mass_current_derivation}
\end{align}
Integration gives conservation of $\mathcal M$. Let
$P(t)=\int_{\R}\mathcal J\,dx$ and
$L(t)=\int_{\R}\rho^2\,dx$. Integration by parts gives
\begin{equation}
	\frac{dP}{dt}=-2\int_{\R}\rho_x\mathcal J\,dx .
	\label{eq:momentum_derivative}
\end{equation}
Similarly, Eq.~\eqref{eq:mass_current_derivation} gives
\begin{align}
	\frac{dL}{dt}
	&=2\int_{\R}\rho\rho_t\,dx
	=-4\int_{\R}\rho\mathcal J_x\,dx
	-6\int_{\R}\rho^2\rho_x\,dx\nonumber\\
	&=4\int_{\R}\rho_x\mathcal J\,dx .
	\label{eq:quartic_derivative}
\end{align}
Therefore $\mathcal K=P+\tfrac12L$ is conserved.
Combining $k_c=-P/\mathcal M$ with
$L=\mathcal M^2\operatorname{IPR}$ proves
Eq.~\eqref{eq:centroidipr}. Unlike $\mathcal K$, the Fourier centroid need not remain constant during a soliton collision.

\section{Rational rogue-wave profiles}
\label{app:rw}
The first- and second-order rational rogue waves at $t_{\mathrm{loc}}=0$ are given below in the convention of Ref.~\cite{Zhang2014}. Let $L_1=E_1+\ii E_2$, $L_2=E_3+\ii E_4$ and
\begin{equation}
	\mathcal Q_n^{\mathrm{src}}(\chi)=-\frac{\bar L_1L_2}{L_1^2}\ee^{\ii a\chi}.
\end{equation}
The corresponding profile in our DNLS convention is $\overline{\mathcal Q_n^{\mathrm{src}}}$, to which the constant phase alignment in Section~\ref{sec:rw} is applied. For first order,
\begin{equation}
	\begin{aligned}
		E_1&=-1-2ac^2\chi^2,& E_2&=2c^2\chi,\\
		E_3&=c(-3+2ac^2\chi^2),& E_4&=2c^3\chi.
	\end{aligned}
\end{equation}
For second order,
\begin{align}
	E_1={}&-9-(54ac^2+36c^4)\chi^2+(24ac^6-12a^2c^4)\chi^4\nonumber\\
	&{}-8a^3c^6\chi^6,\nonumber\\
	E_2={}&6c^2(9\chi+4c^4a^2\chi^5+4c^4\chi^3+4ac^2\chi^3),\nonumber\\
	E_5={}&36-144ac^2\chi^2-144c^4\chi^2-48a^2c^4\chi^4,\label{eq:rw2}\\
	E_3={}&c(E_5-E_1),\nonumber\\
	E_4={}&6c^3(-15\chi+4c^4a^2\chi^5+4c^4\chi^3-12ac^2\chi^3).\nonumber
\end{align}
These give peak moduli $3c$ and $5c$. The time-dependent families are those of Eq.~(15) and Appendix A of \cite{Zhang2014}. Their numerical verification is described in
Appendix~\ref{app:numerical_validation}.

\section{Numerical validation}
\label{app:numerical_validation}

The numerical calculations evaluate the exact reflectionless solution through the linear system \eqref{eq:linear}. To control large exponential factors, each block row is multiplied by
\[
\gamma_j^{\mathrm{row}}=\exp[-\max(\ell_j,0)],
\qquad
\ell_j=\log|\eta_j|.
\]
The corresponding scaled residue is
$\eta_j^{\mathrm{row}}=\exp[\min(\ell_j,0)+\ii\arg\eta_j]$.
This scaling leaves the solution vectors and the reconstruction
$q_N=4\ii\omega^{-2}G$ unchanged.

For both spectra, the reconstructed fields are checked against independent high-precision evaluations of the determinant representation at the collision points and nearby positions. The maximum absolute complex-field discrepancy is below $1.2\times10^{-11}$, and the maximum relative mass error is below $4.1\times10^{-11}$.

Full-field moments are evaluated on $[-100,80)$ with $\Delta x=0.025$, without windowing. Checks use $\Delta x=0.0125$ and the enlarged interval $[-120,100)$. Across the sampled times in both spectra, the maximum boundary amplitude is below $4.5\times10^{-13}$. At complete synchronization, the recorded changes in spectral width and skewness under mesh refinement are below $1.5\times10^{-8}$ and $1.8\times10^{-5}$, respectively. Parseval residuals are below $4\times10^{-14}$.

The spectral-variance decomposition uses spectral derivatives of the complex field. Intensity divisions exclude samples below $10^{-24}$ of the maximum intensity. The maximum relative residual in $\sigma_k^2=V_A+V_C$ is below $4.8\times10^{-9}$. Local chirps are evaluated using finite differences and an amplitude threshold of $10^{-3}$ of each field's peak.

For the amplitude fits in Section~\ref{sec:rw}, the initial values of $a$ are $1.28$, $1.65$, $1.39$, and $1.35$ for events $123$, $12$, $23$, and $13$, respectively. The initial value of $c$ is $|q(0,0)|/(2n+1)$. The tolerances for the optimization variables and the sum of squares are $10^{-10}$ and $10^{-13}$, respectively.

The local errors are evaluated on $\chi\in[-6,6)$ with $\Delta\chi=0.005$ for $t_{\mathrm{loc}}\in[-0.6,0.6]$ in steps of $0.01$ and for $\sigma\in\{0.2,0.35,0.5,0.75\}$. Halving the local spacing and increasing the interval length from 12 to 16 changes the recorded Fourier-magnitude errors by less than $3.5\times10^{-4}$.

The time-dependent rational-wave formulas are checked against the DNLS equation using the normalized residual
\begin{equation}
	\mathcal R_h=
	\frac{|D_t^{(h)}q_R-\ii D_{\chi\chi}^{(h)}q_R
		+D_\chi^{(h)}(|q_R|^2q_R)|}
	{1+|D_t^{(h)}q_R|+|D_{\chi\chi}^{(h)}q_R|
		+|D_\chi^{(h)}(|q_R|^2q_R)|}.
	\label{eq:normalized_rw_residual}
\end{equation}
The derivatives are evaluated using centered finite differences. At $(\chi,t_{\mathrm{loc}})=(0.27,0.13)$, $(-0.43,0.21)$, and $(0.8,-0.17)$, the residual decreases approximately quadratically as $h$ is halved from $2\times10^{-4}$ to $10^{-4}$. Its largest recorded value at $h=10^{-4}$ is approximately $2.2\times10^{-7}$. The time-dependent formulas at $t_{\mathrm{loc}}=0$ also agree with the profiles in Appendix~\ref{app:rw}.

\bibliography{references}
\end{document}